\documentclass{IEEEoj}

\usepackage[T1]{fontenc}

\usepackage{amsmath,amsfonts}
\usepackage[caption=false,font=normalsize,labelfont=sf,textfont=sf]{subfig}
\usepackage{verbatim}
\usepackage{subcaption}
\usepackage{cite}
\usepackage{caption}
\usepackage{amsmath,amssymb,amsfonts}
\usepackage{bm}
\usepackage{graphicx}
\usepackage{graphics}
\usepackage{textcomp}
\usepackage{textgreek}
\usepackage{epstopdf}
\usepackage{float}
\usepackage{url}
\usepackage{pdfpages}
\usepackage{textcomp}
\usepackage{stfloats}
\usepackage{multirow}
\usepackage{mathtools}
\usepackage{epsfig}
\usepackage{array}
\usepackage{multirow}
\usepackage{multicol}
\usepackage{tabularx}
\usepackage{booktabs}
\usepackage{color}
\usepackage{threeparttable}
\usepackage{academicons}
\usepackage{xcolor}
\usepackage{colortbl}
\usepackage[commandnameprefix=ifneeded]{changes}
\usepackage{orcidlink}

\usepackage{amsmath,amssymb,amsfonts}
\usepackage{placeins}
\let\labelindent\relax
\usepackage{enumitem}

\usepackage{stfloats}
\usepackage{amsmath}
\usepackage{array}
\usepackage{hyperref}
\hypersetup{
    colorlinks=true,
    linkcolor=black,
    filecolor=black,
    urlcolor=black,
    citecolor=black
}

\usepackage[cmintegrals]{newtxmath}
\usepackage[linesnumbered,ruled,vlined]{algorithm2e}

\definecolor{orcidlogocol}{HTML}{A6CE39}
\newcommand{\orcidicon}[1]{\href{https://orcid.org/#1}{\textcolor{orcidlogocol}{\aiOrcid}}}

\def\BibTeX{{\rm B\kern-.05em{\sc i\kern-.025em b}\kern-.08em
    T\kern-.1667em\lower.7ex\hbox{E}\kern-.125emX}}
\AtBeginDocument{\definecolor{ojcolor}{cmyk}{0.93,0.59,0.15,0.02}}
\def\OJlogo{\vspace{-4pt}\hskip-4pt}

\begin{document}
\receiveddate{XX Month, XXXX}
\reviseddate{XX Month, XXXX}
\accepteddate{XX Month, XXXX}
\publisheddate{XX Month, XXXX}
\currentdate{XX Month, XXXX}
\doiinfo{OJCOMS.2020.1234567}

\title{Enhanced Scalable, Generalizable, and Transferrable Cross-Domain Invariant Network Analysis and Intrusion Detection System Using Deep Learning}
\author{GEORG THAMER FRANCIS\IEEEauthorrefmark{1}\,\orcidlink{0009-0005-2534-7435}\IEEEmembership{(Graduate Student Member, IEEE)}, AND Selim Akyokus \IEEEauthorrefmark{1}\,\orcidlink{0009-0005-7860-6912}}

\affil{Department of Computer Engineering, Istanbul Medipol University, 34810 Istanbul, Türkiye; Emails:georg.francis@std.medipol.edu.tr, sakyokus@medipol.edu.tr}

\corresp{CORRESPONDING AUTHOR: Georg Francis (e-mail: georg.francis@std.medipol.edu.tr).}

\begin{abstract}
Network domain specific Intrusion Detection Systems(IDS) have diversified to target specific domains or specific attacks per domain, creating a large number of them. Different features, protocols and data scales are the major contributing factors towards this direction. In This study, we propose a cross domain Scalable, generalizable, and transferrable framework we call SGT-CD-IDS-FI\_V2 for detecting attacks on three network domains (general, MQTT protocol, and Industrial IoT) for the purpose of centralizing these IDS systems and detecting invariant features across the network types using deep learning (DL). We carefully selected \color{black}3 datasets from different domains( CICIDS\_2017, MQTT\_IDS\_2020, and Wustl\_IIoT\_2021) involving 15 individual scenarios containing 13 attacks within their binary classification data for 
generalizability, alongside 3 merged scenarios for scalability test and as 6 pairs for train-on-source  test on target transferability test. A Neural network architecture with the Adam solver is used for the generlizability and scalability scenarios(15 + 3), followed by a Domain Adversarial NN(DANN) for Transfer Learning(TL) cross-domain transferability test (3 datasets, 6 source-target pairs) in which we conducted 3 experiments in with a total of 18 executions. The NN-Adam achieved high performance in 12 performance metrics across the generlizability and scalability tests, and DANN\_3 meaningfully transferred in two source-target pairs. 
\end{abstract}

\maketitle

\section{Introduction} \label{Introduction}
\IEEEPARstart{N}{etworks} Intrusion Detection Systems(IDS) have diversified along with the many networking domains and countless attack types evolving daily \cite{SLR-Networks-IDS-2, Attack-Diversity}. Many of these networks are Internet of Things (IoT) based or heterogeneous networking environments \cite{Network-IDS-1}. An IoT network is an ecosystem of devices interacting with each other through the internet \cite{IoT-Define} \cite{IoT-Define-2}. This ecosystem can be in edge \cite{Edge-IoT-Survey}, cloud \cite{Security-IoT-Cloud}, industrial \cite{Review_IoT_IIoT_I4.0}, Medical \cite{IoMT-Review}, agricultural \cite{Agri-IoT-Review}, or other types of environments \cite{IoT-Cloud-Fod-Edge-Review}. Each IoT environment has its own specific vulnerabilities, attacks, IDSs, protocols, and scale \cite{IoT-Envi-Comparison}. Each of these ecosystems is attacked constantly, and thus ecosystem and attack specific security systems emerged to counter them \cite{IoT-IDS-Review} \cite{IDS-Cloud-IoT-Review} \cite{SLR-IDS-IoMT}. This requires different IDS systems to efficiently detect them, while ensuring lightweight \color{black}design and good fitting for the target environment\color{black}.These factors make the idea of a perfect \color{black} all-in-one IDS impossible. However, significant research efforts have led to the development of highly effective IDS solutions.\color{black} AI is currently heavily involved these IDSs \cite{Review-ML-IDS} \cite{SLR-IDS-ML-DL}, mainly through machine learning, deep learning \cite{DL-IDS-IoT-Survey} \cite{DL_CLOUD_EDGE_FOG_IoT_Survey} \cite{Survey-ML-DL-Cybersecurity-IDS}, and feature selection \cite{FS-SLR-Metahruistics-IIoT} \cite{FS-Signifiance-IoT} \cite{IoT-IDS-FS-ML-Review}. The Cross-Domain network analysis field studies the creation of unified IDS systems that work across different networking environments \cite{Cross_Domain_Overview} \cite{SG-Cross-Domain-INA-IDS-DL}, through developing ML/DL models which generalize on multiple domains by testing them on multi domain data and on different data scales. Furthermore, evaluating the models with transfer learning(TL) on different domains data in a train on source test on target pipeline further solidifies the efficiency of that model across the domains included \cite{TL-Intro} \cite{TL-Review} \cite{Survey-DL-TL-IDS}.

In this study, we present an enhanced version of our previous work \cite{SG-Cross-Domain-INA-IDS-DL}, \color{black} named SGT-CDIDS-FI\_V2. The proposed framework is a deep learning-based approach developed using the CICIDS2017, MQTT-IoT-IDS2020, and WUSTL-IIoT-2021 datasets to facilitate the development of cross-domain network intrusion detection systems. \color{black}In this framework, We add a transfer learning test, am enhanced data selection methodology, a more accurate pre-processing pipeline, with better overall planning for the SGT tests. We apply this framework upon the CICIDS\_2017, MQTT\_IDS\_2020, and Wustl\_IIoT\_2021 datasets. We use 7, 4, and 4 separate scenarios from each dataset respectively for the generalizability test, alongside a large scale version of each dataset for scalability test, experimenting with an NN-Adam model with similar parameters to the NN-LBFGS proposed model in our previous work, but with the Adam solver instead of it due to a conflict with the Transfer Learning(TL) model we planned to use in this study. We use Domain Adversarial Neural Networks (DANN) \cite{DANN,DANN-Alignment} for cross-domain network TL, where DANN is a neural architecture that learns domain-invariant features for domain adaptation by training a feature extractor adversarially against a domain classifier (via a gradient reversal layer) while simultaneously minimizing the label classifier’s loss on source data, so features become predictive of the task but indistinguishable between source and target domains. The major technical contributions of this study can be summarized as below:
\begin{itemize}
    \item Proposing SGT-CD-IDS-FI\_V2, an enhanced version of the SG-CD-IDS-FI framework for developing a scalable and generalizable system, with Transferability added into the framework discussion and with better data selection and preprocessing methodology.
    \item Presenting NN-Adam architecture as a Transfer Learning friendly alternative to NN-LBFGS for the generalizability and scalability test, achieving high results on the 3 cross-domain network data benchmarks with network level features.
    \item Identifying cross-domain invariant important features through saliency across 3 network level datasets within our new methodology.
    \item Presenting a Domain Adversarial Neural Networks as a transfer learning method for cross-domain network level transferability, and identifying two source-target benchmark data pairs which transfer meaningfully with this methodology.
\end{itemize}
The remaining of the this paper is as following: 
Section \ref{Sec2-RW} presents related works, \ref{sec:architecture} presents the proposed architecture, section \ref{Sec4-Meth} details the methodology step by step. Section \ref{Sec5-Performance-Analysis} includes performance analysis. Section \ref{Sec6-Discussion} discusses the limitation of the paper and problems faced during implementation, and section \ref{Sec7-Conclusion} concludes the paper. 

\section{\color{black}Related Studies\color{black}}\label{Sec2-RW}
This section summarizes the most recent related works in this research area.

\subsection{Cross-Domain Analysis}
Francis et al. presented \cite{SG-Cross-Domain-INA-IDS-DL} a scalable and generalizable cross-domain invariant feature analysis using NN-LBFGS model with one hidden layer of 100 units, activation function of Relu, and 500 epochs. The work tests three NN types on seven scenarios of the CICIDS\_2017 dataset, four unidirectional and four bidirectional MQTT scenarios, and one Ton\_IoT dataset scenario, then it merges the scenarios into one large datasets for a scalability test and feature importance. The proposed model achieves very high results of 97\% across all generalizability and scalability tests, and invariant features are deduced to be packet length mean and packet length variance across the CICIDS\_2017 and MQTT datasets, alongside multiple other features that were invariant between two out of the four datasets. However, no features were invariant for the Wustl\_IIot\_2021 dataset, which is an acknowledge mistake as this dataset is a system level not a network level dataset like the others. Furthermore, this study does not apply any form of transfer learning and relies in its invariant feature detection on manual matching of feature importance that is internal within the classification algorithm. 

Layeghy et al \cite{CD-ML-NIDS-Evaluation} investigated the cross-domain generlization of ML-based NIDS with an Shapley additive explainable(SHAP) approach for explaining performance gaps.  They tested 3 DL models (Feedforward NN(FNN), Long-Short Term Memory(LSTM), Autoencoder(AE)) and 5 ML models in two modes: Domain-specific (same dataset) and cross-domain (train on source test on target) on NFv2 versions of the BoT-IoT, CIC-2018, ToN-IoT, and UNSW-NB15. The work concludes that Unsupervised models (one class SVM, Isolation Forest) generalized better cross-domain than supervised ones; no model generalized well across all datasets; performance was highly asymmetric when source/target domains were swapped. Major limitation of this study is the usage for default hyperparameters across the algorithms. 

Wang et al. \cite{Transformer_Based_Multi_Source_Transfer_Learning} presents a multi-domain ML model for detecting simultaneous coordinated network attack while addressing the domain offset problem. It used an attention Bi-LSTM and attention mechanism within a multi-domain NN architecture that shares parameters across domains. This was tested on the HTTP traffic, CTU-13, ISCX, KDDcup99, and CCCS-CIC-AndMal-2020 datasets. The model defeated the performance of a Convolutional Neural Network(CNN), LSTM, and decision trees, in detecting abnormal traffic, malware, VPN encapsulation, and Trojan classification with strong generalization and lowered training time. The model however had a weaker detection on the low scale classes of U2R and R2L, requiring further optimization for improved detection on these attacks. 

Chen et al. \cite{CD-Industrial-ID-DL} proposed IADA, an information-enhanced adversarial domain adaptation method based on Gated Recurrent Unit (GRU) for cross-domain industrial IDS. The model handles severly imbalanced traffic data in industrial control system environments. The model is tested on SCADA network layer data, applied to two transfer tasks with cross-domain discrepancy. The model 93.7\% and 91.3\% detection accuracy on two cross-domain transfer tasks. The work however is limited to SCADA/ICS contexts. 

\begin{table*}[htbp!]
\centering
\caption{Comparison of \color{black}Related Studies\color{black}}
\label{tab:related_works}
\renewcommand{\arraystretch}{1.3}
\resizebox{\textwidth}{!}{%
\begin{tabular}{|l|l|l|p{3cm}|p{3.5cm}|p{3.5cm}|}
\hline
\textbf{Work} & \textbf{Field(s)} & \textbf{Proposed Method} & \textbf{Dataset(s)} & \textbf{Key Contribution} & \textbf{Limitation} \\
\hline

Francis et al. \cite{SG-Cross-Domain-INA-IDS-DL} 
& Network Security 
& NN-LBFGS (1 hidden layer, ReLU) 
& CICIDS2017, MQTT, ToN-IoT 
& 97\% across generalizability \& scalability tests; invariant features identified across datasets
& No TL applied; manual feature matching; ToN-IoT is system-level, not network-level \\
\hline

Layeghy et al. \cite{CD-ML-NIDS-Evaluation} 
& Network Security 
& FNN, LSTM, AE, oSVM, Isolation Forest + SHAP 
& NFv2-BoT-IoT, CIC-2018, ToN-IoT, UNSW-NB15 
& SHAP-based explainability of cross-domain gaps; unsupervised models shown to generalize better
& Default hyperparameters used; no TL applied \\
\hline

Wang et al. \cite{Transformer_Based_Multi_Source_Transfer_Learning} 
& Network Security 
& Attention Bi-LSTM, multi-domain NN 
& HTTP, CTU-13, ISCX, KDDcup99, CCCS-CIC-AndMal-2020 
& Multi-domain parameter sharing with attention Bi-LSTM for simultaneous coordinated attack detection
& Weak on minority classes (U2R, R2L) \\
\hline

Chen et al. \cite{CD-Industrial-ID-DL} 
& Industrial Control Systems 
& IADA (GRU-based adversarial DA) 
& SCADA network layer 
& Information-enhanced adversarial DA for cross-domain IDS on imbalanced ICS traffic
& Limited to ICS/SCADA context \\
\hline

Yang et al. \cite{Transformer_Based_Multi_Source_Transfer_Learning} 
& Network Security 
& TrMuIS (CNN-Transformer + Exchange-GAN + Federated TL) 
& KDD99, NSL-KDD, UNSW-NB15, CIC-IDS2017, ISCX2012 
& Multi-source federated TL with privacy preservation and GAN-based minority class augmentation
& 2.6$\times$ training time; 2.7$\times$ GPU memory; poor zero-shot detection \\
\hline

Alalisalem et al. \cite{Cross_Dataset_Transfer_Learning} 
& Network Security 
& MLP + TL-Fz90 / TL-Fz50 / TL-Full fine-tuning 
& CIC-IDS2017 (cross-day) 
& Systematic comparison of TL fine-tuning strategies for temporal domain shift in tabular IDS data
& Binary classification only; no XAI analysis; single source-target pair \\
\hline

Ajakan et al. \cite{DANN} 
& NLP / Sentiment Analysis 
& DANN-mSDA (shallow NN + gradient reversal) 
& Intertwining Moons, Amazon Reviews 
& First formulation of DANN with gradient reversal for domain-invariant feature learning
& Shallow architecture only; limited domain coverage \\
\hline

Ganin et al. \cite{DANN_Training} 
& Computer Vision, NLP, Person Re-ID 
& DANN with CNN + joint optimization 
& Amazon Reviews, MNIST, MNIST-M, SVHN, GTSRB, OFFICE, PRID, VIPeR, CUHK 
& Extended DANN to CNNs with joint optimization; validated across vision, NLP, and re-identification
& Slight overfitting; fails on MNIST$\rightarrow$SVHN adaptation \\
\hline
This Study
& Network Security 
& Wide-NN-Adam and Wide-DANN
& CICIDS\_2017, MQTT\_IDS\_2020, and Wustl-IDS-2021
& A cross-domain invariant features analysis at the general, protocol, and industrial level domains
& While generalizable and scalable, \color{red}not transferrable\color{black}\\
\hline
\end{tabular}%
}
\end{table*}

\subsection{Transfer Learning}
Yang et al. \cite{Transformer_Based_Multi_Source_Transfer_Learning} presented TrMuIS, Transformer Multi-source Transfer Learning with Privacy and Balance. It is a cross-domain IDS combining federated TL, CNN-Transformer feature extraction, Generative Adversarial Networks(GAN)-based augmentation, and privacy preservation. It was tested on the KDD99 and NSL-KDD, and it resulted in high results including the rare attack classes such as U2R, outperforming standards in this cross-domain scenario. This model however is heavyweight, as it consumes 2.6× training time and 2.7× GPU memory overhead. 

Alalisalem et al. \cite{Cross_Dataset_Transfer_Learning} investigated TL strategies to improve cross-dataset generalization of DL-based IDS on tabular network traffic under temporal domain shift. A multi-layer perceptron(MLP) was trained on source day (brute-force + benign) \color{black}and\color{black} adapted to target day (DDoS + benign) using 3 TL strategies applied on preprocessing, baseline training, and fine-tuning. It was tested on CIC-IDS-2017, where it outperformed CNN, LSTM, and BERT. The work however involved no explainable AI analysis for the model.

\subsection{Domain Adversarial Neural Networks}
Ajakan et al. \cite{DANN} proposed the Domain Adversarial Neural Networks (DANN) as a novel domain adaptation method \color{black}that facilitates transfer learning by jointly learning predictive and domain-invariant feature representations.\color{black} It is a NN with a gradient reversal layer, aiming to minimize classification loss while maximizing domain confusion using a feature extractor, label predictor, and a domain classifier. It was tested on the Inter-twinning moons and the Amazon review sentiment analysis benchmark, originally in the form of a NN with marginalized stacked denoising Autoencoders(mSDA). The proposed DANN-mSDA outperformed standard NNs and SVMs, though it was only tested on shallow architecture only. 

Ganin et al. \cite{DANN_Training} used DANN with joint optimization of its functionalities, and in the form of CNN. It was tested on the Amazon Reviews, MNIST, MNIST-M, SVHN, SYN NUMBERS, SYN SIGNS, GTSRB, OFFICE, PRID, VIPeR, and CUHK datasets. It resulted an excellent domain adaptation on sentiment analysis and image classification benchmarks and improved person re-identification. The model has slight overfitting observed in some experiments (target accuracy degrades while source accuracy improves). \color{black}Overall, existing studies have explored cross-domain analysis and transfer learning across various application domains. However, none have investigated cross-domain network intrusion detection spanning general-purpose, protocol-specific, and industrial network environments. The work most closely related to ours is our previous study \cite{SG-Cross-Domain-INA-IDS-DL}. A detailed comparison between prior research and the proposed approach is presented in table 1.\ref{tab:related_works}. \color{black}

\section{Proposed Architecture} \label{sec:architecture}
This section presents SGT-CD-IDS-FI\_V2, a cross-domain network traffic classification framework, and discusses the key considerations for its practical deployment and operation in real-world environments.

\subsection{Framework}
The proposed framework to produce scalable, generalizable, and transferrable IDS systems initiate with selecting datasets within the same features level (Network, Host, Communication) which in our case its network level features datasets. Then it preprocesses these datasets, depending on what needs to be done to get them into binary format, in our case its class renaming and scaling down. The binarization process is recommended in cross domain because cross domain usually involved many results and many experiments, which would be difficult to efficiently analyze all in case of multi-classification, specially with transferability goals ahead. Pre-processing continues with shortcut features identification and removal, and feature names unification, as different datasets had many similar features under different names. Again, feature name unification is very crucial for any transfer-learning model to identify and attempt to transfer across the invariant cross-domain features. After applying the pre-processing steps across all datasets and their scenarios, stage one of experimentation begins as a generalization test, where the proposed model is tested on all of the attack independent scenarios. Given its success, it is passed to the second stage for a scalability test, where it is experimented on the large scale version of the datasets. Saliency analysis is performed within this stage, which identify the most important invariant features across the domains. These features can be passed to stage three, that is transferrability test. The transferability test attempts various transfer learning techniques to find our of a model is transferrable across these domains. 

\begin{figure*}[!t]
  \centering
  \includegraphics[width=\linewidth]{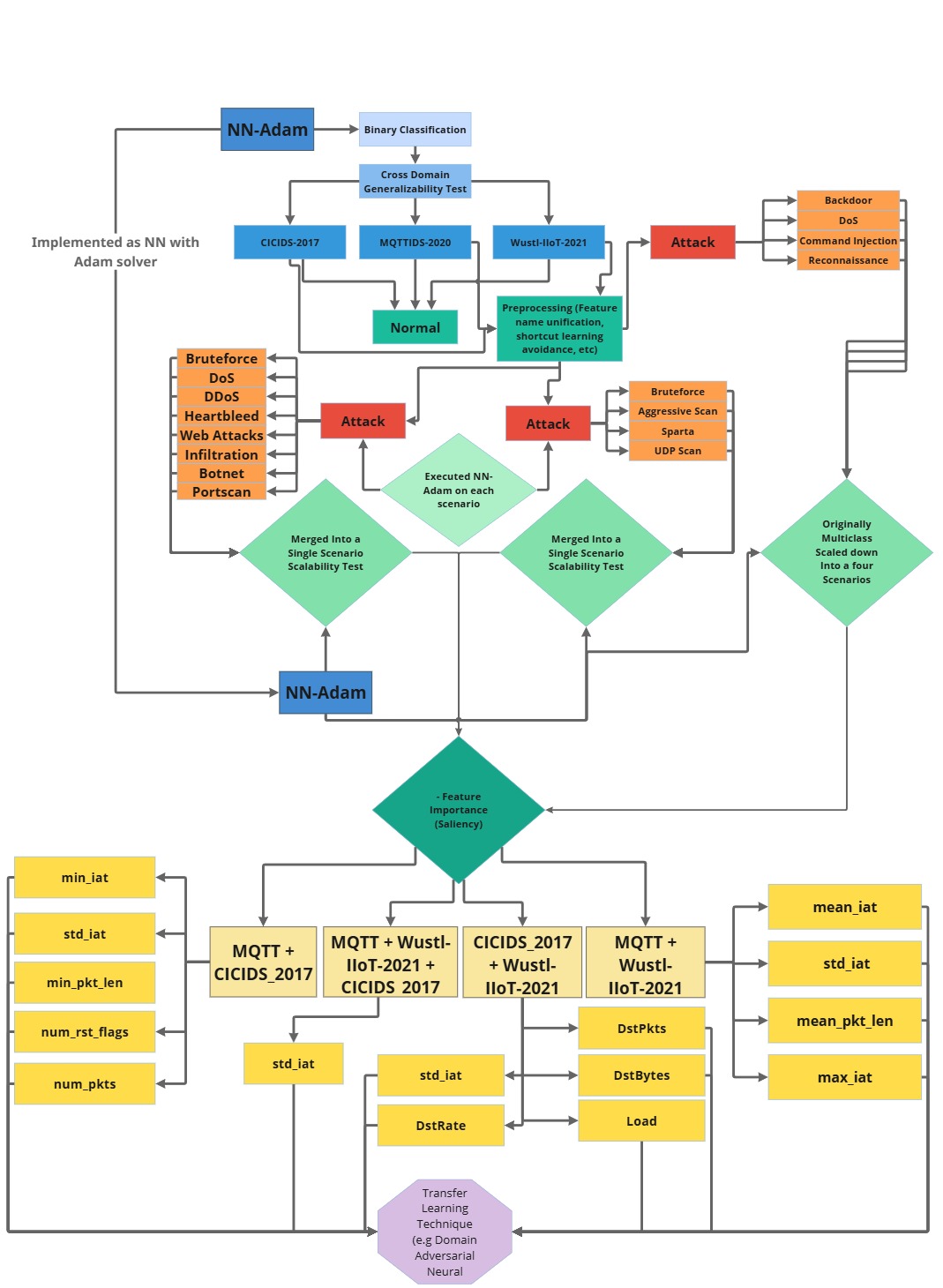}
  \caption{Our Proposed SGT-CD-IDS-FI\_V2 Framework}
  \label{fig:architecture}
\end{figure*}

Figure \ref{fig:architecture} clarifies this recommended process. 

\subsection{Operational Deployment Considerations}\label{subsec:ops-con}
The Operational Deployment Considerations of this framework includes:
\begin{enumerate}
    \item \color{black}In the transferability evaluation, DANN did not transfer meaningfully well across domains using our original NN-Adam parameters, we did two experiments with optimized parameters until we achieved meaningful transferability in two out of the six source-target pairs. This study functions as the baseline for countless future experiments with this framework. The final parameters of this work can be used as the starting point of a future work which continues it, and the entire frameowkr design in is open to diverse experimentation paths such as attempting other transfer learning methods, using different network level data, transferring across domain for the same single attacks, transferring across scenarios in general within each dataset or with other datasets. Our framework can be used as a base to explore all of these paths in future studies, and only then a definite answer to the general research question of this paper can be given. We are answering a more specific research question here, that is to if DANN works under the conditions we have prepared for it. \color{black}
    
    \item While our proposed neural network is relatively small, the deployment of a software which can do any of these tasks independently based on user command or all the time might be energy and RAM consuming, which is not very friendly with network environments, specially Industrial IoT. 
    
    \item While we unified feature names within the data we used, in a heteregenous network environment, different networking devices might have similar features under different names. Therefore, it is crucial to verify that all features being extracting off the environment for the real world testing have unified names. 
\end{enumerate}

\section{Methodology}\label{Sec4-Meth}
This section presents our cross-domain methodology, including the datasets we utilized, the pre-processing steps we applied, and the proposed model in this research.
\subsection{Datasets}
This subsection details the datasets that were selected in this research and the reasons behind selecting them.

\subsubsection{Cross-Domain Datasets Selection}

The selected benchmark datasets were selected so that the CICIDS-2017 dataset represents a general IoT intrusion detection dataset, while Wustl\_IIot\_2021 represents Industrial IoT data, and MQTT-IDS-2020 represents protocol level network data. All within the range of intrusion detection of 15 types of attacks. We made sure that these dataset have common features between them in general before selecting them, and more importantly, we made sure that all selected datasets contain features at the network level. In our previous work \cite{SG-Cross-Domain-INA-IDS-DL}, we used ToN\_IoT, which is at the host level. Furthermore for this study we considered BoT-IoT, XIIoT-ID, and N-BaIoT and were all not selected for failing to match the features in general. 

\FloatBarrier

\subsubsection{CICIDS-2017}
The CICIDS2017 \cite{CIC_IDS_2017_Paper, CIC-IDS2017} dataset includes (Brute Force, file transfer protocol/Secure SHell (FTP/SSH), DoS, Heartbleed, Web Attacks, Infiltration, Botnet, DDoS) captured across 5 days in July 2017, it includes labeled network flows with timestamps, IPs, ports, protocols, and attack classifications in both CSV and PCAP formats, were we work with CSV. \color{black} It provides more than 80 extracted network flow features \color{black}. The dataset was deployed in a hetregenous operating systems environment and a network topology such that it meets all eleven check boxes recognized as mandatory for reliable IDS benchmarks. The scenarios of this data set that were used in this study are highlighted in Table \ref{tab:cicids2017comparison}. 

\subsubsection{Wustl\_IIot\_2021}
The Wustl\_IIot\_2021 dataset \cite{Wustl-IIoT-2021,Wustl-IIoT-2021-Paper, Wustl-IIoT-2021-Paper2} is an intrusion detection testbed that was developed at Washington University to perform real-world IIoT operations, carrying some of the most occurring attacks against IIoT systems. The dataset can be found in IEEE dataport already cleaned, pre-processed, and ready for public use. Its original form contains four types of attacks (Bruteforce, Denial of Service, Command Injection, and Reconnaissance) and benign data, meant for multi-classification. However, we binarize and scale it down as detailed in subsection \ref{subs-preproc}.

\begin{table*}
\centering
\caption{CICIDS\_2017 Dataset Comparison (Adapted From\cite{SG-Cross-Domain-INA-IDS-DL}).}
\renewcommand{\arraystretch}{1.2}
\small
\begin{tabular}{|p{2.5cm}|p{1.2cm}|p{1.2cm}|p{2.0cm}|p{3.0cm}|p{2.2cm}|p{2.2cm}|}
\hline
\textbf{Dataset} & \textbf{File Size} & \textbf{Instances} & \textbf{Attack Types} & \textbf{Specific Attacks} & \textbf{Targets} & \textbf{Attackers} \\
\hline
\textbf{Monday (Benign)} & 156,901 KB & 529,918 & None & Benign traffic only & All systems & None \\
\hline
\textbf{Tuesday (Brute Force)} & 130,919 KB & 445,909 & Brute Force & FTP-Patator, SSH-Patator & Ubuntu Web Server (192.168.10.50) & Kali Linux (205.174.165.73) \\
\hline
\textbf{Wednesday (DoS)} & 218,240 KB & 692,703 & DoS/DDoS and Heartbleed & DoS slowloris, DoS Slowhttptest, DoS Hulk, DoS GoldenEye, Heartbleed & Web Server (192.168.10.50), Ubuntu 12 Server (192.168.10.51) & Kali Linux (205.174.165.73) \\
\hline
\textbf{Thursday Morning (Web)} & 50,424 KB & 170,366 & Web Attacks & Web Brute Force, XSS, SQL Injection & Web Server (192.168.10.50) & Kali Linux (205.174.165.73) \\
\hline
\textbf{Thursday Afternoon (Infiltration)} & 80,529 KB & 288,602 & Infiltration & Dropbox download, Meta exploit, Cool disk infiltration & Windows Vista (192.168.10.8), MAC (192.168.10.25) & Kali Linux (205.174.165.73) \\
\hline
\textbf{Friday Morning (Botnet)} & 56,528 KB & 225,745 & Botnet & Botnet ARES & Multiple Windows machines (192.168.10.5/8/9/14/15) & Kali Linux (205.174.165.73) \\
\hline
\textbf{Friday Afternoon (Port Scan)} & 74,510 KB & 268,267 & Port Scanning & 15 different scan types (sS, sT, sF, sX, sN, sP, sV, sU, sO, sA, sW, sR, sL, sI, b) & Ubuntu 16 (192.168.10.50) & Kali Linux (205.174.165.73) \\
\hline
\textbf{Friday Afternoon (DDoS)} & 74,798 KB & 225,745 & DDoS & DDoS LOIT & Ubuntu 16 (192.168.10.50) & Three Windows 8.1 machines (205.174.165.69-71) \\
\hline
\end{tabular}
\label{tab:cicids2017comparison}
\end{table*}

\subsubsection{MQTT-IDS-2020}
The MQTT\_IDS\_2020 \cite{MQTT-IDS-2020} dataset simulates an MQTT-protocol-based IoT network to support research for attack detection on MQTT protocol. It includes five scenarios generated from a network setup that had twelve sensors, a simulated camera, a broker, and an attack creator. The data is registered as pcap files, containing both attack and normal data.
From these pcap files, three levels of features were extracted and presented by the authors:
\begin{enumerate}
    \item Packet-level
    \item Unidirectional Flow
    \item Bidirectional Flow
\end{enumerate}
In this study however, we did not use any of these levels. Instead we extracted our own features from the provided PCAP files. The reasoning behind this is further clarified in subsection \ref{subs-preproc} point \ref{subsub_ASL}. 

\subsection{Preprocessing Steps} \label{subs-preproc}
\subsubsection{Scaling and Binarization}
The CICIDS\_2017 Seven scenarios labels were binarized to (Normal, Attack) and one shot encoded(1SE) (0,1 respectively) for the algorithmic usage purpose, and then the scenarios were merged into a large scale dataset for scalability test. 
The Wustl-IIoT-2021 dataset came as a large scale dataset from its source with 4 different attacks, we ran a scale down python script to separate each class into its own smaller dataset with each taking an equally distributed number of normal instances, leading to similar binarization and 1SE process.  
 
\subsubsection{Avoiding Shortcut Learning} \label{subsub_ASL}
Many features involved in these datasets have high potential for data leakage, leading to the model not learning any patterns, rather cheats with the few features which directly tell the the label, were those features are typically non-behavioral and mostly contain meta data such as source port number, etc. The features removed from Wustl\_IIot\_2021 and CICIDS-2017 can be seen in Table \ref{tab:removed_features_from_wustl_cicids}.

\begin{table}[htbp]
\caption{Removed Features to Avoid Shortcut Learning}
\begin{center}
\resizebox{0.5\textwidth}{!}{%
\begin{tabular}{|l|l|l|}
\hline
\textbf{Dataset} & \textbf{Feature} & \textbf{Reason} \\
\hline
\multirow{6}{*}{WUSTL-IIoT-2021}
 & SrcAddr/DstAddr & Device/attacker IP \\
 & StartTime/LastTime/RunTime & Temporal leakage \\
 & sIpId/dIpId & Device fingerprint \\
 & sTtl/dTtl & OS fingerprint \\
 & sTos & Near-constant field \\
 & Sport/Dport & Tool-specific port \\
\hline
\multirow{5}{*}{CICIDS2017}
 & Dst Port & Tool/service-specific \\
 & Init\_Win\_bytes\_forward & OS/stack fingerprint \\
 & Init\_Win\_bytes\_backward & OS/stack fingerprint \\
 & Flow Duration & Capture timing leakage \\
 & Source file & Direct label leakage \\
\hline
\end{tabular}
}
\label{tab:removed_features_from_wustl_cicids}
\end{center}
\end{table}

\color{black}In the case of MQTT-IoT-IDS2020, the feature sets provided through the IEEE DataPort repository \color{black}came with many shortcutting and leaking features, with very few behavioral features. The creators however provided PCAP files, in which we extracted our own features by using flow-based statistical feature extraction from raw packet with Deep packet inspection (DPI) / payload parsing for MQTT traffic. The DPI parses the MQTT fixed header to extract protocol-semantic behavioral counters, rather than relying on ports/IP. 

\subsubsection{Feature Name unification}
The three datasets had common features between them but with different names. This can cause confusion in understanding the invariant features, as well as for any potential transfering attempt. We unified the names following the MQTT\_IDS\_2021 convention, and for invariant feature among CICIDS\_2017 and Wustl\_IIot\_2021, we followed the Wustl\_IIot\_2021 convention. Table \ref{tab:feature_unification} lists these changes. 

\begin{table*}[!t]
\centering
\caption{Feature Name Unification Across MQTT-IDS, WUSTL-IIoT-2021, and CICIDS2017 Datasets}
\label{tab:feature_unification}
\renewcommand{\arraystretch}{1.25}
\setlength{\tabcolsep}{5pt}
\begin{threeparttable}
\begin{tabular}{|c|l|l|l|l|c|}
\hline
\textbf{\#} & \textbf{Unified Name} & \textbf{MQTT-IDS} & \textbf{WUSTL-IIoT-2021} & \textbf{CICIDS2017 (Original)} & \textbf{Convention} \\
\hline
\multicolumn{6}{|c|}{\textbf{Concepts Common to All Three Datasets $\rightarrow$ MQTT Naming}} \\
\hline
1  & \texttt{num\_pkts}     & \texttt{num\_pkts}     & \texttt{TotPkts}   & \texttt{Total Fwd Packets} + \texttt{Total Backward Packets}& MQTT \\
2  & \texttt{num\_bytes}    & \texttt{num\_bytes}    & \texttt{TotBytes}  & \texttt{Total Length of Fwd/Bwd Packets} (sum)\tnote{a} & MQTT \\
3  & \texttt{min\_pkt\_len} & \texttt{min\_pkt\_len} & \texttt{Min}       & \texttt{Min Packet Length} & MQTT \\
4  & \texttt{max\_pkt\_len} & \texttt{max\_pkt\_len} & \texttt{Max}       & \texttt{Max Packet Length} & MQTT \\
5  & \texttt{mean\_pkt\_len}& \texttt{mean\_pkt\_len}& \texttt{Mean}      & \texttt{Packet Length Mean} & MQTT \\
6  & \texttt{mean\_iat}     & \texttt{mean\_iat}     & \texttt{SIntPkt}\tnote{b}   & \texttt{Flow IAT Mean} & MQTT \\
7  & \texttt{std\_iat}      & \texttt{std\_iat}      & \texttt{SrcJitter}\tnote{b} & \texttt{Flow IAT Std} & MQTT \\
8  & \texttt{max\_iat}      & \texttt{max\_iat}      & \texttt{IdleTime}  & \texttt{Flow IAT Max} & MQTT \\
9  & \texttt{Label}         & \texttt{Label}         & \texttt{Label}     & \texttt{Label} & MQTT (exact) \\
\hline
\multicolumn{6}{|c|}{\textbf{Concepts Common to CICIDS2017 and MQTT-IDS $\rightarrow$ MQTT Naming}} \\
\hline
10 & \texttt{std\_pkt\_len}  & \texttt{std\_pkt\_len}  & --- & \texttt{Packet Length Std} & MQTT \\
11 & \texttt{min\_iat}       & \texttt{min\_iat}       & --- & \texttt{Flow IAT Min} & MQTT \\
12 & \texttt{num\_psh\_flags}& \texttt{num\_psh\_flags}& --- & \texttt{PSH Flag Count} & MQTT \\
13 & \texttt{num\_rst\_flags}& \texttt{num\_rst\_flags}& --- & \texttt{RST Flag Count} & MQTT \\
14 & \texttt{num\_urg\_flags}& \texttt{num\_urg\_flags}& --- & \texttt{URG Flag Count} & MQTT \\
15 & \texttt{num\_syn\_flags}& \texttt{num\_syn\_flags}& --- & \texttt{SYN Flag Count} & MQTT \\
16 & \texttt{num\_fin\_flags}& \texttt{num\_fin\_flags}& --- & \texttt{FIN Flag Count} & MQTT \\
17 & \texttt{num\_ack\_flags}& \texttt{num\_ack\_flags}& --- & \texttt{ACK Flag Count} & MQTT \\
\hline
\multicolumn{6}{|c|}{\textbf{Concepts Common to CICIDS2017 and WUSTL-IIoT Only $\rightarrow$ WUSTL Naming}} \\
\hline
18 & \texttt{SrcPkts}  & --- & \texttt{SrcPkts}  & \texttt{Total Fwd Packets} & WUSTL \\
19 & \texttt{DstPkts}  & --- & \texttt{DstPkts}  & \texttt{Total Backward Packets} & WUSTL \\
20 & \texttt{SrcBytes} & --- & \texttt{SrcBytes} & \texttt{Total Length of Fwd Packets} & WUSTL \\
21 & \texttt{DstBytes} & --- & \texttt{DstBytes} & \texttt{Total Length of Bwd Packets} & WUSTL \\
22 & \texttt{Load}     & --- & \texttt{Load}     & \texttt{Flow Bytes/s} & WUSTL \\
23 & \texttt{Rate}     & --- & \texttt{Rate}     & \texttt{Flow Packets/s} & WUSTL \\
24 & \texttt{SrcRate}  & --- & \texttt{SrcRate}  & \texttt{Fwd Packets/s} & WUSTL \\
25 & \texttt{DstRate}  & --- & \texttt{DstRate}  & \texttt{Bwd Packets/s} & WUSTL \\
\hline
\end{tabular}
\end{threeparttable}
\end{table*}

\subsubsection{Final Datasets Samples}
Overall, after all these pre-processing steps, the datasets look like as presented in Tables \ref{tab:cic_sample},\ref{tab:mqtt-sample}, and \ref{tab:wustl-sample}. 

\begin{table*}[htbp]
\centering
\caption{Preprocessed CICIDS\_2017 feature sample}
\resizebox{\textwidth}{!}{%
\begin{tabular}{@{}rrrrrrrrrrrr@{}}
\toprule
\shortstack{Total Fwd\\Packets} & \shortstack{Total Bwd\\Packets} & \shortstack{Total Len\\Bwd Pkts} & \shortstack{Flow\\Bytes/s} & \shortstack{Bwd\\Pkts/s} & \shortstack{Flow IAT\\Std} & \shortstack{Flow IAT\\Min} & \shortstack{Fwd Pkt\\Len Std} & \shortstack{Min Pkt\\Length} & SrcBytes & \shortstack{num\\bytes} & Label \\
\midrule
1 & 1 & 6  & 137931.0345 & 22988.50575 & 0           & 87  & 0           & 6   & 6   & 12  & 0 \\
2 & 1 & 0  & 0           & 31.84341531 & 66505.51409 & 79  & 0           & 0   & 0   & 0   & 0 \\
5 & 3 & 18 & 143726.7501 & 2705.444707 & 968.5931133 & 1   & 105.9002413 & 258 & 407 & 425 & 0 \\
2 & 3 & 18 & 253.5318394 & 70.42551094 & 35475.83634 & 1   & 10.8        & 6   & 0   & 18  & 0 \\
4 & 0 & 0  & 6.960722384 & 1.160120397 & 1989795.618 & 1   & 0           & 6   & 24  & 24  & 1 \\
4 & 0 & 0  & 6.965678072 & 1.160946345 & 1988842.64  & 192 & 0           & 6   & 24  & 24  & 1 \\
5 & 0 & 0  & 8.854771128 & 1.475795188 & 1693320.734 & 1   & 0           & 6   & 30  & 30  & 1 \\
5 & 0 & 0  & 8.867989337 & 1.477998223 & 1688823.374 & 1   & 0           & 6   & 30  & 30  & 1 \\
4 & 0 & 0  & 7.086316353 & 1.181052725 & 1955373.356 & 1   & 0           & 6   & 24  & 24  & 1 \\
5 & 0 & 0  & 8.859873133 & 1.476645522 & 1689027.533 & 1   & 0           & 6   & 30  & 30  & 1 \\
5 & 0 & 0  & 4.032905281 & 0.67215088  & 3718679.002 & 208 & 0           & 6   & 30  & 30  & 1 \\
\bottomrule
\end{tabular}%
}
\label{tab:cic_sample}
\end{table*}

\begin{table*}[htbp]
\centering
\caption{Preprocessed Behavioral MQTT\_IDS\_2020 Feature Sample}
\resizebox{\textwidth}{!}{%
\begin{tabular}{@{}rrrrrrrrrrrr@{}}
\toprule
\shortstack{num\\pkts} & \shortstack{mean\\iat} & \shortstack{std\\iat} & \shortstack{mean\\pkt\_len} & \shortstack{num\\bytes} & \shortstack{num\_psh\\flags} & \shortstack{std\\pkt\_len} & \shortstack{min\\pkt\_len} & \shortstack{max\\pkt\_len} & \shortstack{mqtt\\pkts} & \shortstack{mqtt\\connects} & Label \\
\midrule
5 & 0.000242949 & 0.00023075   & 54.4        & 272 & 1 & 3.2         & 52 & 60  & 1 & 0 & 0 \\
7 & 0.000283639 & 0.000323121  & 75.85714286 & 531 & 3 & 38.07672169 & 52 & 160 & 3 & 1 & 0 \\
5 & 0.000349224 & 0.000397403  & 54.4        & 272 & 1 & 3.2         & 52 & 60  & 1 & 0 & 0 \\
3 & 3.040037513 & 1.023944497  & 60          & 180 & 0 & 0           & 60 & 60  & 0 & 0 & 1 \\
3 & 3.040041924 & 1.023962021  & 60          & 180 & 0 & 0           & 60 & 60  & 0 & 0 & 1 \\
3 & 3.040043473 & 1.023975492  & 60          & 180 & 0 & 0           & 60 & 60  & 0 & 0 & 1 \\
7 & 0.001038154 & 0.000894604  & 66          & 462 & 3 & 19.27248223 & 52 & 100 & 3 & 1 & 0 \\
7 & 0.001039346 & 0.000776351  & 66.14285714 & 463 & 3 & 19.52601614 & 52 & 101 & 3 & 1 & 0 \\
7 & 0.000726819 & 0.000735771  & 63.42857143 & 444 & 3 & 16.88496493 & 52 & 101 & 3 & 1 & 0 \\
5 & 0.000967503 & 0.001016494  & 54.4        & 272 & 1 & 3.2         & 52 & 60  & 1 & 0 & 0 \\
5 & 0.000967801 & 0.000923662  & 54.4        & 272 & 1 & 3.2         & 52 & 60  & 1 & 0 & 0 \\
\bottomrule
\end{tabular}%
}\label{tab:mqtt-sample}
\end{table*}

\begin{table*}[htbp]
\centering
\caption{Preprocessed Wustl-IIoT-2021 data sample}
\resizebox{\textwidth}{!}{%
\begin{tabular}{@{}rrrrrrrrrrrrrrrrr@{}}
\toprule
TcpRtt & SynAck & \shortstack{SApp\\Bytes} & \shortstack{SrcJit\\Act} & \shortstack{Dst\\Loss} & \shortstack{Dst\\Load} & \shortstack{Src\\Rate} & Rate & \shortstack{DstJit\\Act} & \shortstack{Dst\\Rate} & Load & \shortstack{Src\\Load} & \shortstack{DApp\\Bytes} & \shortstack{Dst\\Pkts} & \shortstack{Src\\Loss} & \shortstack{Dst\\Bytes} & Label \\
\midrule
0.001266 & 0.001176 & 24  & 0          & 2 & 67122.95313 & 169.692856 & 320.530945 & 0 & 131.983337 & 154609.0469 & 87486.09375 & 20 & 8 & 2 & 508 & 0 \\
0.00131  & 0.001308 & 24  & 0          & 2 & 67576.54688 & 170.839584 & 322.696991 & 0 & 132.875229 & 155653.8438 & 88077.29688 & 20 & 8 & 2 & 508 & 0 \\
0.000766 & 0.00069  & 24  & 0          & 2 & 68735.15625 & 173.768646 & 328.229675 & 0 & 135.153397 & 158322.5469 & 89587.39063 & 20 & 8 & 2 & 508 & 0 \\
0        & 0        & 0   & 419.338813 & 0 & 0           & 3.372473   & 3.372473   & 0 & 0          & 1672.746582 & 1672.746582 & 0  & 0 & 3 & 0   & 1 \\
0        & 0        & 476 & 525.146562 & 0 & 0           & 3.714227   & 3.714227   & 0 & 0          & 1842.256714 & 1842.256714 & 0  & 0 & 0 & 0   & 0 \\
0        & 0        & 0   & 0          & 0 & 0           & 0          & 0          & 0 & 0          & 0           & 0           & 0  & 0 & 2 & 0   & 1 \\
0.00067  & 0.000659 & 24  & 0          & 2 & 86038.85156 & 168.044632 & 369.698181 & 0 & 168.044632 & 174766.4219 & 88727.57031 & 20 & 6 & 2 & 384 & 0 \\
0        & 0        & 0   & 0          & 0 & 0           & 500000     & 500000     & 0 & 0          & 248000000   & 248000000   & 0  & 0 & 2 & 0   & 1 \\
0.000672 & 0.000671 & 24  & 0          & 2 & 68642.38281 & 173.534119 & 327.786682 & 0 & 134.970978 & 158108.8594 & 89466.47656 & 20 & 8 & 2 & 508 & 0 \\
0.000704 & 0.000702 & 24  & 0          & 2 & 65486.92188 & 165.556824 & 312.718445 & 0 & 128.766418 & 150840.6563 & 85353.74219 & 20 & 8 & 2 & 508 & 0 \\
\bottomrule
\end{tabular}%
}
\label{tab:wustl-sample}
\end{table*}

\subsection{Experimented Algorithm}
This subsection discusses the algorithms experimented in this study. 
\subsubsection{NN-Adam}
Our proposed model is a wide neural network architecture with 1 hidden layer of 100 units, adam solver, relu activation function, 500 epochs, learning rate of 0.001, 0.1 dropous, and enabled early stopping. Its a similar model to what we proposed in the previous work \cite{SG-Cross-Domain-INA-IDS-DL} except for two major differences:
\begin{itemize}
    \item Using adam solver instead of L-BFGS, and the reasons is due to the intention of applying the domain adversarial neural network (DANN) for the transferability test later. DANN is adversarial, it has a gradient reversal layer and a minimax objective. We anticipated that L-BFGS will struggle with this because:
    \begin{enumerate}
        \item It assumes a single, consistent loss landscape
        \item Adversarial training makes the loss landscape non-stationary, since the
        feature extractor and domain classifier are updated in opposition to one another.
        \item L-BFGS is a full-batch method, while DANN typically requires stochastic
        (mini-batch) training for the gradient reversal to behave well.
    \end{enumerate}
    Therefore, we adopted Adam as the solver best suited to work consistently across both
    the initial model and the subsequent DANN-based transferability experiments.
\end{itemize}
Therefore, we selected adam as a more stochastic (mini-batch) friendly solver, and the fact that it relies on recent first- and second-moment estimates of the gradient (with exponential decay), so it adapts quickly as the landscape moves. The hyperparameters and architectural settings of the proposed NN-Adam model are provided in Table \ref{tab:NN-Adam-Param}. The pseudocode describing its training, evaluation, and feature importance analysis is presented in Algorithm \ref{alg:NN-adam}.  

\begin{table}[!t]
\renewcommand{\arraystretch}{1.1}
\caption{Parameter Summary: NN-Adam Implementation}
\label{tab:NN-Adam-Param}
\centering
\begin{tabular}{ll}
\hline
\textbf{Parameter} & \textbf{NN-Adam} \\
\hline
\textbf{Solver} & \textbf{Adam} \\
\textbf{Architecture} & \textbf{1 hidden layer (100 units)} \\
Activation function & Relu \\
Regularization & alpha = 0.0001 \\
Batch size & auto/200 (default) \\
Tolerance & 1e-4 \\
Max iterations & 500 \\
Early stopping & Enabled \\
Random seed & 42 \\
Learning rate & 0.001 \\
Dropout rate & 0.1 \\
\hline
\end{tabular}
\end{table}

\color{black}
\begin{algorithm}[htbp!] 
\caption{NN-Adam Training and Evaluation}\label{alg:NN-adam}
\KwIn{\\
    \hspace*{1em}\textbf{Data:} training set $D_{train}=\{(x_i,y_i)\}$ with $x_i\in\mathbb{R}^d$, $y_i\in\{0,1\}$ (0 = Normal, 1 = Attack); validation set $D_{val}$; test set $D_{test}$\\
    \hspace*{1em}\textbf{Architecture:} hidden units $h=100$ (ReLU), dropout $p=0.1$, one logit output\\
    \hspace*{1em}\textbf{Adam:} learning rate $\eta=0.001$, $\beta_1=0.9$, $\beta_2=0.999$, $\epsilon=10^{-8}$\\
    \hspace*{1em}\textbf{Training:} batch size $B=200$, max epochs $E=500$, patience $=10$, tolerance $\tau=10^{-4}$}
\KwOut{Trained parameters $\theta^*$ with the lowest validation loss; test metrics $\mathcal{M}$; feature importance $s_j$ for each feature $j$}

Initialize $\theta$ (weights and biases of $d \rightarrow h \rightarrow 1$); $m \leftarrow 0$; $v \leftarrow 0$; $t \leftarrow 0$\;
$L^* \leftarrow \infty$; $c \leftarrow 0$\;

\For{$epoch = 1$ \KwTo $E$}{
    \ForEach{shuffled mini-batch $(X_b, y_b)$ of size $B$ from $D_{train}$}{
        $t \leftarrow t + 1$\;
        $\hat{y}_b \leftarrow f_\theta(X_b)$ \tcp*{ReLU hidden layer with dropout, logit output}
        $g \leftarrow \nabla_\theta \, \mathcal{L}_{BCE}(\hat{y}_b, y_b)$\;
        $m \leftarrow \beta_1 m + (1-\beta_1)\, g$\;
        $v \leftarrow \beta_2 v + (1-\beta_2)\, g^2$\;
        $\hat{m} \leftarrow m/(1-\beta_1^{\,t})$; $\hat{v} \leftarrow v/(1-\beta_2^{\,t})$\;
        $\theta \leftarrow \theta - \eta\, \hat{m}/(\sqrt{\hat{v}}+\epsilon)$\;
    }
    $L_{val} \leftarrow \mathcal{L}_{BCE}(f_\theta(X_{val}), y_{val})$ \tcp*{no dropout}
    \eIf{$L_{val} < L^* - \tau$}{
        $L^* \leftarrow L_{val}$; $\theta^* \leftarrow \theta$; $c \leftarrow 0$\;
    }{
        $c \leftarrow c + 1$\;
        \lIf{$c \geq$ patience}{\textbf{break}}
    }
}
$\theta \leftarrow \theta^*$ \tcp*{restore best-validation weights}

\BlankLine
\textbf{Evaluation on $D_{test}$:}\\
\Indp
    $p \leftarrow \sigma(f_\theta(X_{test}))$; $\hat{y} \leftarrow \mathbb{1}[p \geq 0.5]$ \tcp*{eval mode, no dropout}
    Compute confusion matrix (TP, TN, FP, FN)\;
    $\mathcal{M} \leftarrow$ Accuracy, Precision, Recall, F1, AUC, MCC, Cohen's $\kappa$, Log Loss, MAE, MSE, RMSE, $R^2$\;
    95\% CIs: Wilson score for Accuracy, Precision, Recall and Specificity; Wald for F1\;
\Indm

\BlankLine
\textbf{Saliency (gradient-based feature importance):}\\
\Indp
    \For{each feature $j = 1$ \KwTo $d$}{
        $s_j \leftarrow \dfrac{1}{|D_{test}|}\sum_{x \in X_{test}} \left|\dfrac{\partial f_\theta(x)}{\partial x_j}\right|$ \tcp*{gradient of the attack logit}
    }
    Rank features by $s_j$ and report the top 20\;
\Indm
\Return $\theta^*$, $\mathcal{M}$, $s$\;
\end{algorithm}
\color{black}

\subsubsection{Domain Adversarial Neural Network(DANN)}
We experimented with DANN as a potential transfer learning method for the cross-domain networks. The NN of DANN utilized the same parameters of the proposed NN-ADAM model. We ran three different experiments, in which the last (Experiment 3) resulted in two source-target pairs to transfer meaningfully. The model has a shared feature extractor (Linear, BatchNorm, ReLU, Dropout; 100 units), a label predictor that classifies traffic as Normal or Attack, and a domain classifier that predicts whether a sample comes from the source network data or the target network data. A gradient reversal layer (GRL) sits before the domain classifier. It multiplies the gradient by α on the backward pass, so the feature extractor learns representations that support attack detection but do not reveal the domain. Each training step pairs a source mini-batch with a target mini-batch. The reversal strength α rises from 0 to 1 over training. The model uses Adam as its main solver. After training in each exeperiment, the model is evaluated on the source test set and the full target set. In addition to the Gradient-based saliency gives class importance and domain sensitivity for each feature, and these are combined into a cross-domain score that favors features useful for detection but uninformative about the domain. Each experiment includes a round robin pairing run (6 runs total) of the CICIDS-2017, MQTT\_ids\_2020, and Wustl\_IIoT\_2021 datasets.

\paragraph{Experiment 1:}
The model is executed with the same parameters of the NN-Adam, namely a hidden layer of 100 ReLU units, Adam with a learning rate of $10^{-3}$, dropout of 0.1, a batch size of 200, and class-weighted cross-entropy for the label predictor. The domain-adaptation settings were a domain-loss weight of $\lambda=0.1$, a GRL schedule $\alpha = 2/(1+e^{-10p})-1$ with $p$ the training progress over the maximum of 500 epochs, and a domain classifier with 64 hidden units. All experiments used the six ordered source-target pairs of CICIDS2017, WUSTL-IIoT-2021, and MQTT-IoT-2020, with binary labels (Normal/Attack), features aligned by shared column name, and a fixed 70/15/15 stratified source split. Source and target mini-batches were passed through the network in separate forward passes, and each epoch was bounded by the shorter of the two loaders. Features were standardized with a scaler fitted on the full source data and applied to the target. Training stopped early after 10 epochs without improvement in the source validation loss.

\paragraph{Experiment 2:}
This experiment changed the training procedure while keeping the architecture. Source and target batches were concatenated into a single forward pass through the feature extractor, with the label predictor applied to the source portion only and the domain classifier applied to the full mixed batch. The domain loss was computed as one mean over the mixed batch with $\lambda=0.2$. The schedule of $\alpha$ was decoupled from the maximum number of epochs and ramped from 0 to 1 over 10 epochs. The shorter loader was cycled so that each epoch covered the longer dataset, capped at 1000 steps. The batch size was increased to 1024, the maximum number of epochs was reduced to 100, and the early-stopping patience was raised to 15. The scaler was fitted on the source training split only, and standardized features were clipped to $\pm10\sigma$.

\paragraph{Experiment 3:}
This experiment tuned the regularization and adversarial strength on top of Experiment 2. The learning rate was reduced to $5\times10^{-4}$, weight decay of $10^{-4}$ was added, and dropout was increased to 0.2. The domain-loss weight was raised to $\lambda=0.5$, and the domain classifier was widened to 128 hidden units. Inputs were passed through a signed $\log(1+|x|)$ transform before standardization, and the clipping threshold was tightened to $\pm5\sigma$. Checkpoint selection and the early-stopping counter started only after the 10-epoch ramp, so the restored model was trained at full adversarial strength. In addition to the previous metrics, we recorded the discriminator accuracy per epoch, the restored epoch, the area under the precision--recall curve, balanced accuracy, and the F1-score at a threshold selected on the source validation set. \color{black} Successful transfer learning was achieved in two of the six scenarios evaluated. The experiment parameters are listed in Table \ref{tab:dann_v3_params}, and the corresponding pseudocode is provided in Algorithm \ref{alg:dann_v3}. \color{black}

\begin{table}[t]
\centering
\caption{DANN\_E3 configuration.}
\label{tab:dann_v3_params}
\renewcommand{\arraystretch}{1.1}
\begin{tabular}{@{}ll@{}}
\toprule
\textbf{Parameter} & \textbf{Value} \\
\midrule
\multicolumn{2}{@{}l}{\textit{Architecture}} \\
Feature extractor & Linear(100)--BN--ReLU--Dropout \\
Label predictor & Linear(100)--BN--ReLU--Dropout--Linear(2) \\
Domain classifier & Linear(128)--BN--ReLU--Linear(2) \\
Dropout rate & 0.2 \\
\midrule
\multicolumn{2}{@{}l}{\textit{Optimization}} \\
Optimizer & Adam \\
Learning rate & $5\times10^{-4}$ \\
Weight decay (L2) & $10^{-4}$ \\
Batch size (per domain) & 1024 \\
Max.\ epochs & 100 \\
Max.\ steps per epoch & 1000 \\
Classifier loss & Class-weighted cross-entropy \\
Early-stopping patience & 15 epochs \\
Checkpoint warm-up & 10 epochs \\
\midrule
\multicolumn{2}{@{}l}{\textit{Domain adaptation}} \\
Domain-loss weight $\lambda$ & 0.5 \\
GRL schedule & $\alpha = \frac{2}{1+e^{-\gamma p}}-1,\ \gamma=10$ \\
Ramp length & 10 epochs \\
\midrule
\multicolumn{2}{@{}l}{\textit{Preprocessing and protocol}} \\
Input transform & $\mathrm{sign}(x)\log(1+|x|)$ \\
Standardization & Fitted on source training split \\
Clipping & $\pm5\sigma$ \\
Source split (train/val/test) & 70/15/15, stratified \\
Split seed / training seed & 42 / 42 \\
\bottomrule
\end{tabular}
\end{table}

\begin{algorithm}[htbp!]
\caption{DANN\_V3 training and evaluation}
\label{alg:dann_v3}
\KwIn{Labeled source $\mathcal{D}_s$, unlabeled target $\mathcal{D}_t$, weight $\lambda$, ramp length $R$, patience $P$, warm-up $W$}

Align $\mathcal{D}_s,\mathcal{D}_t$ on shared features; binarize labels\;
Split $\mathcal{D}_s$ into train/val/test; apply signed $\log(1+|x|)$\;
Fit scaler on source train; standardize all sets and clip to $\pm5\sigma$\;
Initialize feature extractor $G_f$, label predictor $G_y$, domain classifier $G_d$\;
\For{epoch $e = 1,\dots,E_{\max}$}{
    \For{step $= 1,\dots,S$ \tcp*{shorter loader is cycled}}{
        Draw source batch $(x_s,y_s)$ and target batch $x_t$\;
        $\alpha \gets 2/(1+e^{-\gamma p})-1$, with $p$ the progress over $R$ epochs\;
        $f \gets G_f([x_s;x_t])$ \tcp*{single mixed forward pass}
        $\mathcal{L}_y \gets \mathrm{WeightedCE}(G_y(f_s),\,y_s)$\;
        $\mathcal{L}_d \gets \mathrm{CE}(G_d(\mathrm{GRL}_\alpha(f)),\,d)$, $d\in\{\text{src},\text{tgt}\}$\;
        Update $G_f,G_y,G_d$ with Adam on $\mathcal{L}_y + \lambda\,\mathcal{L}_d$\;
    }
    Compute source validation loss; log discriminator accuracy\;
    \uIf{$e > W$ \textbf{and} validation loss improved}{
        Save checkpoint; reset patience counter\;
    }
    \uElseIf{$e > W$}{
        Increment patience counter; \textbf{stop} if it reaches $P$\;
    }
}
Restore best checkpoint\;
Evaluate on source test and full target; compute CORAL and proxy $\mathcal{A}$-distance\;
\end{algorithm}

\subsection{Time and Space Complexity For the proposed models}
The time and \color{black}space complexity for the proposed models \color{black}are presented in this subsection. The parameters denoted are as follows:

\subsubsection{NN-Adam Parameters}
d = number of input features, \color{black}P is the total number of trainable parameters (weights plus biases)\color{black}, k = number of output units, E = number of epochs, n = number of training samples, B = batch size, h= the number of hidden units, m (first moment) = an exponential moving average of the gradients, and v (second moment) an exponential moving average of the squared gradients.

\paragraph{Time complexity}
Per sample (forward + backward): about $3 \times 100(d + k)$
multiply-adds, which is $O(100 \cdot (d + k))$.
Per epoch: $O(n \cdot 100 \cdot (d + k))$.
Total training: $O(E \cdot n \cdot 100 \cdot (d + k))$, with $E \leq 500$.
Since $h$ is a constant, this simplifies to $O(E \cdot n \cdot (d + k))$.
For binary classification ($k = 1$ or $2$), it is effectively $O(E \cdot n \cdot d)$.
Prediction: $O(100 \cdot (d + k))$ per sample, which is $O(d + k)$.

\paragraph{Space complexity}
Weights and biases: $\approx 100(d + k) + 100 + k$.
Gradients and Adam moments ($m$, $v$): another ${\sim}3 \times 100(d + k)$.
Best-weights copy for early stopping: another $100(d + k)$.
Batch activations ($B = 200$): $200 \times (100 + k)$ values.
Dataset: $n \cdot d$.
Total: $O(n \cdot d + 100 \cdot (d + k))$, which simplifies to $O(n \cdot d + d + k)$.
The model itself takes about $500 \cdot (d + k)$ floats.
The dataset usually dominates.

Furthermore, the per-epoch computational complexity and dataset memory consumption can be seen in table \ref{tab:NN-Adam-Complexity}. 

\begin{table*}[!t]
\centering
\caption{Per-Epoch Computational Cost and Dataset Memory for NN-Adam}
\label{tab:NN-Adam-Complexity}
\renewcommand{\arraystretch}{1.2}
\footnotesize
\setlength{\tabcolsep}{6pt}
\begin{tabular}{lcccccc}
\toprule
\textbf{Dataset} & $\bm{d}$ & $\bm{P}$ & \textbf{Training $n$ (90\%)} & \textbf{Mult-adds per epoch ($\approx 3nP$)} & \textbf{Worst case (500 epochs)} & \textbf{Dataset memory} \\
\midrule
CICIDS\_2017      & 73 & 7,501 & 2,547,666 & $5.7 \times 10^{10}$ & $2.9 \times 10^{13}$ & 1.65 GB \\
WUSTL\_IIoT\_2021 & 34 & 3,601 & 1,075,018 & $1.2 \times 10^{10}$ & $5.8 \times 10^{12}$ & 325 MB \\
MQTT\_IoT\_2020   & 18 & 2,001 & 373,414   & $2.2 \times 10^{9}$  & $1.1 \times 10^{12}$ & 60 MB \\
\bottomrule
\end{tabular}
\end{table*}

\subsubsection{Domain Adversarial Neural Network Parameters}
\paragraph{Time complexity}
Let $h=100$ be the width of the feature extractor and label predictor, $h_d=128$ the width of the domain classifier, $B=1024$ the batch size per domain, and $d$ the number of shared input features. The parameter counts are $P_f=100d+300$ for the feature extractor, $P_y=10{,}502$ for the label predictor, and $P_d=13{,}442$ for the domain classifier. At each step, $B$ source and $B$ target rows pass through the feature extractor and the domain classifier, and only the $B$ source rows pass through the label predictor. The GRL adds no multiply-adds, since it is the identity in the forward pass and a scaling by $-\alpha$ in the backward pass.

Per step (forward + backward): about $3B\,(2P_f + P_y + 2P_d) \approx 3B\,(200d + 3.8\times10^{4})$ multiply-adds, which is $O\!\big(B\cdot h\,(d + h + h_d)\big)$.

Per epoch: the shorter loader is cycled, and an epoch consists of $S=\min\!\big(\max(\lfloor 0.7\,n_s/B\rfloor,\lfloor n_t/B\rfloor),\,S_{\max}\big)$ steps with $S_{\max}=1000$. The cost is $O(n_{\mathrm{eff}}\cdot h\,(d+h+h_d))$ with $n_{\mathrm{eff}}=SB\le 1.02\times10^{6}$. Each epoch also includes one forward pass over the source validation set, $O(n_{\mathrm{val}}\cdot h\,(d+h+h_d))$ with $n_{\mathrm{val}}=0.15\,n_s$.

Total training: $O\big(E\,(n_{\mathrm{eff}}+n_{\mathrm{val}})\cdot h\,(d + h + h_d)\big)$, with $E\le 100$.

Since $h$ and $h_d$ are constants, this simplifies to $O(E\cdot(n_{\mathrm{eff}}+n_{\mathrm{val}})\cdot(d+c))$ with $c=h+h_d$. For the binary output ($k=2$) the cost is effectively $O(E\cdot n_{\mathrm{eff}}\cdot d)$ for large $d$. For the shared feature counts used here ($d_c\in\{8,16\}$), the $d$-independent head term accounts for 91--94\% of the per-step cost.

Prediction uses only the feature extractor and label predictor: $P_f+P_y\approx 100d+1.1\times10^{4}$ multiply-adds per sample, which is $O(d+h)$. The CORAL and proxy $\mathcal{A}$-distance diagnostics operate on subsamples of at most 5{,}000 rows and add a negligible cost that does not depend on $n$.

\paragraph{Space complexity}
\begin{itemize}
\item Weights and biases (including BatchNorm scale and shift): $P=P_f+P_y+P_d=100d+24{,}244$.
\item Gradients and Adam moments ($m$, $v$): another $3P$.
\item Best-weights copy for checkpoint selection: another $\approx P$ (plus 656 BatchNorm buffer values).
\item Model state in total: $\approx 5P = 500d+121{,}220$ floats.
\item Batch activations ($B=1024$ per domain): $\approx B\,(2d+1.5\times10^{3})$ values, about $1.6\times10^{6}$ floats ($\approx 6.5$~MB).
\item Dataset: $(n_s+n_t)\cdot d$ values, since both domains must be resident during training.
\end{itemize}
Total: $O\big((n_s+n_t)\cdot d + h\,(d+h+h_d)\big)$, which simplifies to $O((n_s+n_t)\cdot d)$. The model itself takes about $5P\approx 1.3\times10^{5}$ floats ($\approx 0.5$~MB), so the datasets dominate memory. The per-epoch computational cost and dataset memory for each source-target pair are given in Table~\ref{tab:DANN-Complexity}.

\begin{table*}[!t]
\centering
\caption{Per-Epoch Computational Cost and Dataset Memory for DANN ($d_c$--100--[100--2 $\|$ 128--2]). $d_s$ and $d_t$ are the source and target feature counts, and $d_c$ is the number of shared features; memory counts one float32 copy of both domains; per-epoch cost excludes validation.}
\label{tab:DANN-Complexity}
\renewcommand{\arraystretch}{1.2}
\footnotesize
\setlength{\tabcolsep}{4pt}
\resizebox{\textwidth}{!}{%
\begin{tabular}{lccccccc}
\toprule
\textbf{Source $\rightarrow$ Target} & $\bm{d_s / d_t}$ & $\bm{d_c}$ & $\bm{P}$ & \textbf{Steps/epoch} $\bm{S}$ & \textbf{Mult-adds per epoch ($\approx 3SB(2P_f{+}P_y{+}2P_d)$)} & \textbf{Worst case (100 epochs)} & \textbf{Dataset memory} \\
\midrule
CICIDS\_2017 $\rightarrow$ MQTT\_IoT\_2020      & 75 / 18 & 16 & 25,844 & 1000 & $1.3 \times 10^{11}$ & $1.3 \times 10^{13}$ & 208 MB \\
CICIDS\_2017 $\rightarrow$ WUSTL\_IIoT\_2021    & 75 / 34 & 16 & 25,844 & 1000 & $1.3 \times 10^{11}$ & $1.3 \times 10^{13}$ & 258 MB \\
WUSTL\_IIoT\_2021 $\rightarrow$ CICIDS\_2017    & 34 / 75 & 16 & 25,844 & 1000 & $1.3 \times 10^{11}$ & $1.3 \times 10^{13}$ & 258 MB \\
WUSTL\_IIoT\_2021 $\rightarrow$ MQTT\_IoT\_2020 & 34 / 18 & 8  & 25,044 & 816  & $9.9 \times 10^{10}$ & $9.9 \times 10^{12}$ & 51 MB \\
MQTT\_IoT\_2020 $\rightarrow$ CICIDS\_2017      & 18 / 75 & 16 & 25,844 & 1000 & $1.3 \times 10^{11}$ & $1.3 \times 10^{13}$ & 208 MB \\
MQTT\_IoT\_2020 $\rightarrow$ WUSTL\_IIoT\_2021 & 18 / 34 & 8  & 25,044 & 1000 & $1.2 \times 10^{11}$ & $1.2 \times 10^{13}$ & 51 MB \\
\bottomrule
\end{tabular}}
\end{table*}

\subsection{Further implementation details}
We applied a train/test/val split at 15\% test rate, 15\% validation, and 70\% training. 
After merging, the preprocessed CICIDS-2017 ended up being 873,834 KB in size, with 283,074,3 instances and 73 features. The Behavioural MQTT\_ids\_2020 was 38,071 KB, and contained 414,904 instances and 18 features, and the Wustl\_IIoT\_2021 dataset was 268,388 KB with 119,446,4 instances and contained 34 features. All of the feature counts are without the label features, with each having one. 

\section{Performance Analysis}\label{Sec5-Performance-Analysis}
This section presents performance analysis, including the experimental setup, metrics, and results. 

\subsection{Experimental Setup and Implementation details}
Our experiments were conducted on a Lenovo Ideapad 3, which has a 12th Gen Intel(R) Core(TM) i7-12850H 2.30 GHzm, Invidia RTX3050 GPU, and $16 GB$ installed RAM and operates on a 64-bit Windows 11 system. 
We use visual studio code as the integrated developement environments, with PyTorch for implementation of the NN and DANN models. 

\subsection{Performance Evaluation}
For evaluation, we use  classification (confusion matrix) calculations, training time, error metrics, and transfer learning metrics. 

\subsubsection{Classification metrics}
Let $TP$, $TN$, $FP$ and $FN$ denote the number of true positives, true
negatives, false positives and false negatives, respectively, where the
positive class corresponds to \textit{Attack} and the negative class to
\textit{Normal/BENIGN}. The classification metrics can be seen in equations \ref{eq:acc}, \ref{eq:prec}, \ref{eq:rec}, \ref{eq:f1}, \ref{eq:mcc}, \ref{eq:kappa}, \ref{eq:kappa_terms}, and \ref{eq:FPR}. 

\begin{equation}
\mathrm{Accuracy}=\frac{TP+TN}{TP+TN+FP+FN}
\label{eq:acc}
\end{equation}

\begin{equation}
\mathrm{Precision}=\frac{TP}{TP+FP}
\label{eq:prec}
\end{equation}

\begin{equation}
\mathrm{Recall}\;(\mathrm{Sensitivity})=\frac{TP}{TP+FN}
\label{eq:rec}
\end{equation}

\begin{equation}
F_{1}=\frac{2\,\mathrm{Precision}\cdot\mathrm{Recall}}
{\mathrm{Precision}+\mathrm{Recall}}=\frac{2TP}{2TP+FP+FN}
\label{eq:f1}
\end{equation}

\begin{equation}
\resizebox{\columnwidth}{!}{$
\mathrm{Matthews\ Correlation\ Coefficient\ (MCC)}
=
\frac{TP\cdot TN-FP\cdot FN}
{\sqrt{(TP+FP)(TP+FN)(TN+FP)(TN+FN)}}
$}
\label{eq:mcc}
\end{equation}

\begin{equation}
\kappa=\frac{p_{o}-p_{e}}{1-p_{e}}
\label{eq:kappa}
\end{equation}

\noindent where, with $N=TP+TN+FP+FN$,
\begin{equation}
\resizebox{\columnwidth}{!}{$
p_{o}=\mathrm{Accuracy},\qquad
p_{e}=\frac{(TP+FP)(TP+FN)+(TN+FN)(TN+FP)}{N^{2}}.
$}
\label{eq:kappa_terms}
\end{equation}

\begin{equation}
    \mathrm{FPR} = \frac{\mathrm{FP}}{\mathrm{FP} + \mathrm{TN}}
    \label{eq:FPR}
\end{equation}

\subsubsection{Score based metrics}
Let $s_{i}=\hat{p}_{i}=P(\text{attack}\mid \mathbf{x}_{i})$ be the predicted probability, and let $\mathcal{P}$ and $\mathcal{N}$ be the sets of positive ($n_{+}$) and negative ($n_{-}$) samples. The score based metrics equations can be seen in equations \ref{eq:auc}, \ref{eq:logloss}.

\begin{equation}
\mathrm{AUC}=\frac{1}{n_{+}n_{-}}\sum_{i\in\mathcal{P}}\sum_{j\in\mathcal{N}}
\mathbf{1}\!\left[s_{i}>s_{j}\right]
=\int_{0}^{1}\mathrm{TPR}\big(\mathrm{FPR}^{-1}(t)\big)\,dt
\label{eq:auc}
\end{equation}

\begin{equation}
\mathcal{L}_{\mathrm{log}}=-\frac{1}{N}\sum_{i=1}^{N}
\Big[y_{i}\log\hat{p}_{i}+(1-y_{i})\log\!\left(1-\hat{p}_{i}\right)\Big]
\label{eq:logloss}
\end{equation}

\subsubsection{Error Metrics}
The equations for the error metrics can be seen in equations \ref{eq:mae} and \ref{eq:rmse}.

\begin{equation}
\mathrm{MAE}=\frac{1}{N}\sum_{i=1}^{N}\left|y_{i}-\hat{y}_{i}\right|
\label{eq:mae}
\end{equation}

\begin{equation}
\mathrm{RMSE}=\sqrt{\mathrm{MSE}}
=\sqrt{\frac{1}{N}\sum_{i=1}^{N}\left(y_{i}-\hat{y}_{i}\right)^{2}}
\label{eq:rmse}
\end{equation}

\subsubsection{Transfer Learning Metrics}
Let $X_{s}\in\mathbb{R}^{n_{s}\times d}$ and $X_{t}\in\mathbb{R}^{n_{t}\times d}$
be the source and target representations, with covariance matrices $C_{s}$ and
$C_{t}$. The CORAL distance is
\begin{equation}
d_{\mathrm{CORAL}}(X_{s},X_{t})=\frac{1}{4d^{2}}\left\|C_{s}-C_{t}\right\|_{F}^{2}
\label{eq:coral}
\end{equation}
\noindent where
\begin{equation}
C=\frac{1}{n-1}\left(X^{\top}X-\frac{1}{n}\left(\mathbf{1}^{\top}X\right)^{\top}
\left(\mathbf{1}^{\top}X\right)\right).
\label{eq:cov}
\end{equation}

The proxy $\mathcal{A}$-distance, with $\varepsilon$ the held-out error of a logistic-regression source-versus-target discriminator, is

\begin{equation}
\hat{d}_{\mathcal{A}}=2\left(1-2\varepsilon\right),
\qquad \hat{d}_{\mathcal{A}}\in[0,2]
\label{eq:adist}
\end{equation}

and the relative gap reduction achieved by the learned DANN features is

\begin{equation}
\mathrm{Reduction}\,(\%)=\frac{m_{\mathrm{input}}-m_{\mathrm{feat}}}
{m_{\mathrm{input}}}\times 100
\label{eq:reduction}
\end{equation}

\noindent where $m\in\{d_{\mathrm{CORAL}},\hat{d}_{\mathcal{A}}\}$.

\subsection{Reporting of confidence interval}
\label{subsec:conf-interval-protocol}
Unless stated otherwise, each configuration is trained once with a fixed random seed (\texttt{random\_state} $=42$), controlling both weight initialization and the stratified data partition, so that all reported runs are exactly reproducible. The data are split in a stratified manner into 70\% training, 15\% validation, and 15\% test, and all metrics are computed on the held-out test set. We report \emph{95\% two-sided confidence intervals} (CIs) for accuracy, precision, recall, and F1. CIs are computed analytically rather than by resampling: accuracy, precision, recall, and specificity are treated as binomial proportions and bracketed with the \emph{Wilson score interval} ($z=1.96$), each over its own denominator the full test set for accuracy, the predicted-positive pool ($TP+FP$) for Attack precision, the actual-positive pool ($TP+FN$) for Attack recall, and the actual-negative pool ($TN+FP$) for Normal recall (specificity). Because the F1-score is a harmonic mean of two ratios rather than a single binomial proportion, its interval is obtained with a normal (Wald) approximation, $F_1 \pm 1.96\sqrt{F_1(1-F_1)/n_{\text{test}}}$; all intervals are clipped to $[0,1]$. These intervals therefore quantify finite-sample uncertainty on a fixed test set for a single trained model, and do not capture seed-to-seed training variability. We additionally report the total number of misclassified instances ($FP+FN$) alongside each interval.

\subsection{Results}
Our experiments were run on three datasets: CICIDS\_2017, MQTT-IDS-2020, and Wustl\_IIot\_2021. We experimented with the NN-Adam model for generalizability and scalability, and then DANN for train on source test on target transferability. The results for each dataset are as following:

\subsubsection{CICIDS-2017 Results}
The results of NN-Adam for classification, score based, training time, and error metrics for the CICIDS\_2017 dataset can be seen in Table \ref{tab:NN-Adam_performance_CICIDS_dataset}.

\begin{enumerate}
    \item Classification Metrics Results: On the individual scenarios, the NN-Adam scored an accuracy >98.30\% < 99.99\% on all of the scenarios, with similar performance upon the other classification metrics. Only two below-high performance (Web Attacks, FTP\&SSH Patator). The only below average performance can be seen on the infiltration scenario, scoring 75\%, 50\%, 60\%, 0.61, and 0.6 on precision, recall, F1-score, MCC, and cohen's kappa. We reason the low score due to data imbalance, in which we opted to keep to maintain realism of the data. On the scalability test, NN-Adam scored between 94.61\% and 99.79\% on the classification metrics and 0.9378 on both MCC and cohen's kappa. 
    \item Score based metrics: NN-Adam had a similar performance on AUC with the classification metrics, it only went below 99\% on the infiltration scenario, were it got 79\%. It had a low log loss of <0.046 on all scenarios. 
    
    \item Error Metrics Results: NN-Adam MAE was below 0.02 and an RMSE $<0.1405$ (Brier $\approx 0.0196$) for all scenarios, including the scalability test. 
    \item The training time for 5 of the individiual scenarios was below 97.54s, while for the FTP-SSH Patators scenarios it was 162.7s, and for the multiclass DoS it was 400.5s, and for the scalability test it was 1588.62s. We acknowledge that while these training scores are good, they are not optimum, and could use future enhancements. 
\end{enumerate}

\begin{table*}[!t]
\centering
\caption{Comprehensive results of the \color{black} NN-Adam \color{black} architecture across CICIDS2017 datasets.}
\resizebox{\textwidth}{!}{%
\begin{tabular}{|c|c|c|c|c|c|c|c|c|c|c|c|}
\hline
\textbf{Training Time} & \textbf{Accuracy} & \textbf{Precision} & \textbf{Recall} & \textbf{F1-Score} & \textbf{AUC} & \textbf{MCC} & \textbf{Cohen's Kappa} & \textbf{Log Loss} & \textbf{MAE} & \textbf{RMSE} & \textbf{FPR} \\
\hline
\multicolumn{12}{|c|}{\textbf{All Combined (With Normal Data, 1-Shot Encoded)}} \\
\hline
1588.6247s & 98.03\% & 94.61\% & 95.41\% & 95.01\% & 99.79\% & 0.9378 & 0.9378 & 0.0458 & 0.0197 & 0.1405 & 1.33\% \\
\hline
\multicolumn{12}{|c|}{\textbf{Friday Afternoon - DDoS}} \\
\hline
56.1600s & 99.89\% & 99.92\% & 99.89\% & 99.90\% & 99.99\% & 0.9977 & 0.9977 & 0.0045 & 0.0011 & 0.0335 & 0.11\% \\
\hline
\multicolumn{12}{|c|}{\textbf{Friday Afternoon - PortScan}} \\
\hline
96.9363s & 99.98\% & 99.99\% & 99.98\% & 99.99\% & 99.99\% & 0.9997 & 0.9997 & 0.0017 & 0.0002 & 0.0128 & 0.01\% \\
\hline
\multicolumn{12}{|c|}{\textbf{Friday Morning - Bot}} \\
\hline
97.5333s & 99.56\% & 95.19\% & 60.34\% & 73.86\% & 99.50\% & 0.756 & 0.7365 & 0.0136 & 0.0044 & 0.0663 & 0.03\% \\
\hline
\multicolumn{12}{|c|}{\textbf{Thursday Afternoon - Infiltration}} \\
\hline
37.2493s & 99.99\% & 75.00\% & 50.00\% & 60.00\% & 79.90\% & 0.6123 & 0.6 & 0.0008 & 0.0001 & 0.0096 & 0.00\% \\
\hline
\multicolumn{12}{|c|}{\textbf{Thursday Morning - Web Attacks (Brute force/XSS/SQL Injection)}} \\
\hline
35.8713s & 99.48\% & 75.46\% & 88.38\% & 81.41\% & 99.62\% & 0.8141 & 0.8115 & 0.015 & 0.0052 & 0.0719 & 0.37\% \\
\hline
\multicolumn{12}{|c|}{\textbf{Tuesday - FTP-Patator \& SSH-Patator}} \\
\hline
162.7021s & 99.26\% & 99.56\% & 76.59\% & 86.58\% & 99.54\% & 0.8699 & 0.8621 & 0.0227 & 0.0074 & 0.0859 & 0.01\% \\
\hline
\multicolumn{12}{|c|}{\textbf{Wednesday - Multiclass DoS}} \\
\hline
400.5055s & 98.30\% & 95.78\% & 99.75\% & 97.72\% & 99.81\% & 0.9642 & 0.9637 & 0.0446 & 0.017 & 0.1302 & 2.53\% \\
\hline
\end{tabular}%
}
\label{tab:NN-Adam_performance_CICIDS_dataset}
\end{table*}

\subsubsection{MQTT-IDS-2020 Results}
The results of NN-Adam for classification, score based, training time, and error metrics for the behavioral MQTT-IDS-2020 dataset can be seen in \color{black}Table\color{black} \ref{tab:NN-Adam_performance_mqtt_datasets}.

\begin{enumerate}
    \item Classification Metrics Results: NN-Adam scored near perfect accuracies on all scenarios and classification metrics, including the scalability test (99\% - 100\%). 
    \item Score based metrics: NN-Adam had a similar performance on AUC, with am overall low log loss of <0.038.
    \item Error Metrics Results: NN-Adam MAE was overall below 0.0015, while RMSE overall below 0.0391.
    \item The training time for 3 scenarios was <32.84s, while the it was 110.82s for the Sparta scenario and 137.76s for the Scalability test. 
\end{enumerate}

\begin{table*}[htbp]
\centering
\caption{Comprehensive results of the NN[100] relu/adam d0.1 architecture across MQTT IDS datasets.}
\resizebox{\textwidth}{!}{%
\begin{tabular}{|c|c|c|c|c|c|c|c|c|c|c|c|}
\hline
\textbf{Training Time} & \textbf{Accuracy} & \textbf{Precision} & \textbf{Recall} & \textbf{F1-Score} & \textbf{AUC} & \textbf{MCC} & \textbf{Cohen's Kappa} & \textbf{Log Loss} & \textbf{MAE} & \textbf{RMSE} & \textbf{FPR} \\
\hline
\multicolumn{12}{|c|}{\textbf{MQTT IDS Behavioral (Full)}} \\
\hline
137.7666s & 100.00\% & 100.00\% & 99.95\% & 99.98\% & 100.00\% & 0.9998 & 0.9998 & 0.0001 & 0 & 0.0057 & 0.00\% \\
\hline
\multicolumn{12}{|c|}{\textbf{MQTT Brute Force}} \\
\hline
32.8433s & 99.85\% & 99.72\% & 99.95\% & 99.84\% & 100.00\% & 0.9969 & 0.9969 & 0.0038 & 0.0015 & 0.0391 & 0.25\% \\
\hline
\multicolumn{12}{|c|}{\textbf{Scan - Aggressive}} \\
\hline
6.4279s & 100.00\% & 100.00\% & 100.00\% & 100.00\% & 100.00\% & 1 & 1 & 0.0003 & 0 & 0 & 0.00\% \\
\hline
\multicolumn{12}{|c|}{\textbf{Scan - UDP}} \\
\hline
11.2220s & 100.00\% & 100.00\% & 100.00\% & 100.00\% & 100.00\% & 1 & 1 & 0.0001 & 0 & 0 & 0.00\% \\
\hline
\multicolumn{12}{|c|}{\textbf{Sparta}} \\
\hline
110.8234s & 100.00\% & 100.00\% & 100.00\% & 100.00\% & 100.00\% & 1 & 1 & 0.0001 & 0 & 0 & 0.00\% \\
\hline
\end{tabular}%
}
\label{tab:NN-Adam_performance_mqtt_datasets}
\end{table*}

\subsubsection{Wustl\_IIot\_2021 Results}
The results of NN-Adam for classification, score based, training time, and error metrics for the Wustl\_IIoT\_2021 dataset can be seen in \color{black}Table\color{black} \ref{tab:NN-Adam_performance_wustl_iiot_datasets}.

\begin{enumerate}
    \item Classification Metrics Results: NN-Adam scored near perfect accuracies (\%99.76-\%99) on all scenarios. It also achieved high results on all other classification metrics (>92.31\%) across all scenarios, including scalability test, with the exception of the Backdoor scenario where it had a recall of 75\%, an F1-Score of 84.21\%, and an MCC and Cohen's kappa of 84.84\% and 84.2\% respectively.
    \item Score based metrics: NN-Adam had a similar performance on AUC (99.98\% - 100\%), with an overall low log loss of <0.0054.
    \item Error Metrics Results: NN-Adam MAE was overall <0.0024, while RMSE overall  <0.0486.
    \item The training time for 3 scenarios was <51.24s, while the it was 134.42s for the reconnaissance scenario and 290.28s for the Scalability test. 
\end{enumerate}


\begin{table*}[htbp]
\centering
\caption{Comprehensive results of the NN[100] relu/adam d0.1 architecture across WUSTL-IIoT-2021 datasets.}
\resizebox{\textwidth}{!}{%
\begin{tabular}{|c|c|c|c|c|c|c|c|c|c|c|c|}
\hline
\textbf{Training Time} & \textbf{Accuracy} & \textbf{Precision} & \textbf{Recall} & \textbf{F1-Score} & \textbf{AUC} & \textbf{MCC} & \textbf{Cohen's Kappa} & \textbf{Log Loss} & \textbf{MAE} & \textbf{RMSE} & \textbf{FPR} \\
\hline
\multicolumn{12}{|c|}{\textbf{WUSTL-IIoT-2021 (Shortcut Learning Avoided, One-Shot Encoded)}} \\
\hline
290.2863s & 99.87\% & 99.95\% & 98.31\% & 99.12\% & 99.99\% & 0.9905 & 0.9905 & 0.0032 & 0.0013 & 0.0357 & 0.00\% \\
\hline
\multicolumn{12}{|c|}{\textbf{Backdoor}} \\
\hline
41.6923s & 99.98\% & 96.00\% & 75.00\% & 84.21\% & 99.98\% & 0.8484 & 0.842 & 0.0006 & 0.0002 & 0.0147 & 0.00\% \\
\hline
\multicolumn{12}{|c|}{\textbf{Command Injection}} \\
\hline
47.7364s & 99.99\% & 100.00\% & 92.31\% & 96.00\% & 100.00\% & 0.9607 & 0.96 & 0.0002 & 0.0001 & 0.0085 & 0.00\% \\
\hline
\multicolumn{12}{|c|}{\textbf{DoS}} \\
\hline
51.2478s & 99.76\% & 99.00\% & 99.93\% & 99.47\% & 100.00\% & 0.9932 & 0.9931 & 0.0054 & 0.0024 & 0.0486 & 0.28\% \\
\hline
\multicolumn{12}{|c|}{\textbf{Reconnaissance}} \\
\hline
134.4210s & 99.87\% & 95.59\% & 100.00\% & 97.75\% & 100.00\% & 0.977 & 0.9768 & 0.003 & 0.0013 & 0.0365 & 0.14\% \\
\hline
\end{tabular}%
}
\label{tab:NN-Adam_performance_wustl_iiot_datasets}
\end{table*}

\begin{figure*}[!htbp]
  \centering
  \includegraphics[width=\linewidth]{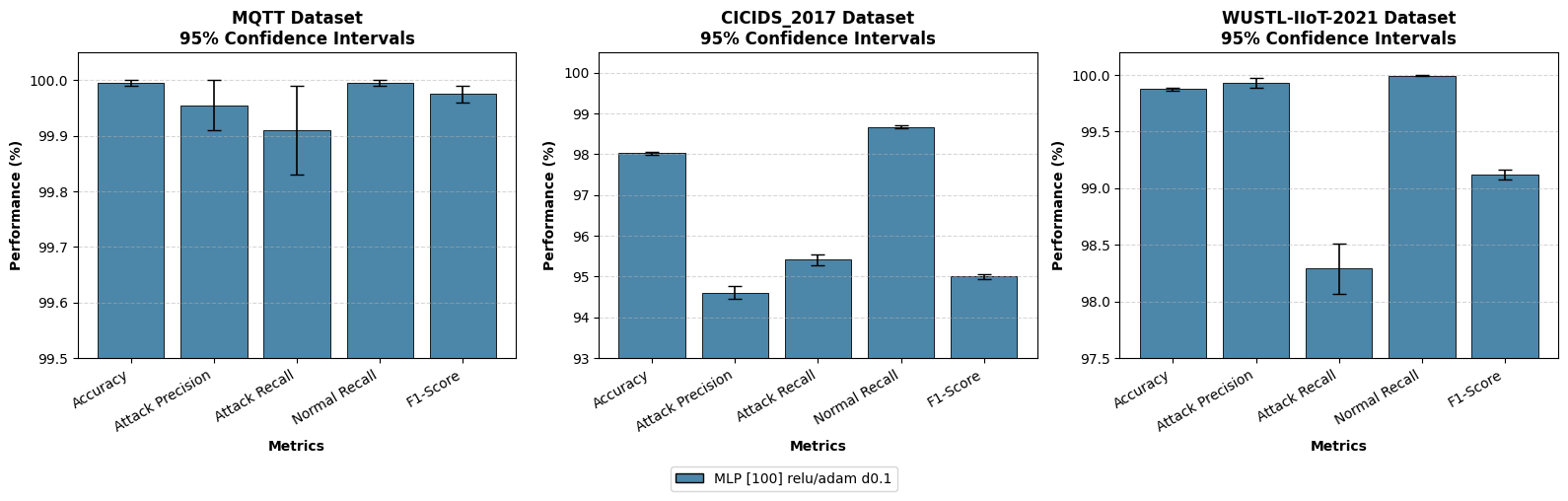}
  \caption{Bargraphs of confidence intervals per dataset per metrics per algorithm }
  \label{fig:Confidence_Intervals_Bar_graph}
\end{figure*}

Furthermore, we support our testing results with confidence interval analysis per metric per algorithm per dataset category for quantifing uncertainties. This can be seen in Table \ref{tab:MLP_CI_all_datasets}, and in diagrams in Figure \ref{fig:Confidence_Intervals_Bar_graph}

\begin{table*}[htbp]
\centering
\caption{Confidence intervals (95\%) of the NN[100] relu/adam d0.1 architecture across all datasets.}
\resizebox{\textwidth}{!}{%
\begin{tabular}{|c|c|c|c|c|c|}
\hline
\textbf{Accuracy CI (95\%)} & \textbf{Attack Precision CI (95\%)} & \textbf{Attack Recall CI (95\%)} & \textbf{Normal Recall CI (95\%)} & \textbf{F1-Score CI (95\%)} & \textbf{Errors} \\
\hline
\multicolumn{6}{|c|}{\cellcolor{gray!25}\textbf{CICIDS2017}} \\
\hline
\multicolumn{6}{|c|}{\textbf{All Combined (With Normal Data, 1-Shot Encoded)}} \\
\hline
[97.98\%, 98.07\%] & [94.45\%, 94.76\%] & [95.27\%, 95.55\%] & [98.63\%, 98.70\%] & [94.94\%, 95.07\%] & 8386 \\
\hline
\multicolumn{6}{|c|}{\textbf{Friday Afternoon - DDoS}} \\
\hline
[99.85\%, 99.92\%] & [99.86\%, 99.95\%] & [99.83\%, 99.92\%] & [99.82\%, 99.93\%] & [99.87\%, 99.93\%] & 38 \\
\hline
\multicolumn{6}{|c|}{\textbf{Friday Afternoon - PortScan}} \\
\hline
[99.97\%, 99.99\%] & [99.97\%, 100.00\%] & [99.95\%, 99.99\%] & [99.96\%, 100.00\%] & [99.97\%, 100.00\%] & 7 \\
\hline
\multicolumn{6}{|c|}{\textbf{Friday Morning - Bot}} \\
\hline
[99.48\%, 99.63\%] & [91.11\%, 97.45\%] & [54.66\%, 65.75\%] & [99.94\%, 99.98\%] & [73.35\%, 74.37\%] & 126 \\
\hline
\multicolumn{6}{|c|}{\textbf{Thursday Afternoon - Infiltration}} \\
\hline
[99.98\%, 100.00\%] & [30.06\%, 95.44\%] & [18.76\%, 81.24\%] & [99.99\%, 100.00\%] & [59.54\%, 60.46\%] & 4 \\
\hline
\multicolumn{6}{|c|}{\textbf{Thursday Morning - Web Attacks (Brute force/XSS/SQL Injection)}} \\
\hline
[99.39\%, 99.56\%] & [70.91\%, 79.50\%] & [84.45\%, 91.42\%] & [99.54\%, 99.70\%] & [80.93\%, 81.89\%] & 132 \\
\hline
\multicolumn{6}{|c|}{\textbf{Tuesday - FTP-Patator \& SSH-Patator}} \\
\hline
[99.20\%, 99.32\%] & [99.10\%, 99.79\%] & [74.72\%, 78.36\%] & [99.98\%, 99.99\%] & [86.32\%, 86.84\%] & 493 \\
\hline
\multicolumn{6}{|c|}{\textbf{Wednesday - Multiclass DoS}} \\
\hline
[98.22\%, 98.38\%] & [95.57\%, 95.97\%] & [99.69\%, 99.79\%] & [97.35\%, 97.59\%] & [97.63\%, 97.81\%] & 1762 \\
\hline
\multicolumn{6}{|c|}{\cellcolor{gray!25}\textbf{MQTT IDS}} \\
\hline
\multicolumn{6}{|c|}{\textbf{MQTT IDS Behavioral (Full)}} \\
\hline
[99.99\%, 100.00\%] & [99.91\%, 100.00\%] & [99.83\%, 99.99\%] & [99.99\%, 100.00\%] & [99.96\%, 99.99\%] & 2 \\
\hline
\multicolumn{6}{|c|}{\textbf{MQTT Brute Force}} \\
\hline
[99.68\%, 99.93\%] & [99.39\%, 99.87\%] & [99.73\%, 99.99\%] & [99.46\%, 99.89\%] & [99.72\%, 99.95\%] & 7 \\
\hline
\multicolumn{6}{|c|}{\textbf{Scan - Aggressive}} \\
\hline
[99.77\%, 100.00\%] & [43.85\%, 100.00\%] & [43.85\%, 100.00\%] & [99.77\%, 100.00\%] & [100.00\%, 100.00\%] & 0 \\
\hline
\multicolumn{6}{|c|}{\textbf{Scan - UDP}} \\
\hline
[99.92\%, 100.00\%] & [64.57\%, 100.00\%] & [64.57\%, 100.00\%] & [99.92\%, 100.00\%] & [100.00\%, 100.00\%] & 0 \\
\hline
\multicolumn{6}{|c|}{\textbf{Sparta}} \\
\hline
[99.99\%, 100.00\%] & [99.82\%, 100.00\%] & [99.82\%, 100.00\%] & [99.98\%, 100.00\%] & [100.00\%, 100.00\%] & 0 \\
\hline
\multicolumn{6}{|c|}{\cellcolor{gray!25}\textbf{WUSTL-IIoT-2021}} \\
\hline
\multicolumn{6}{|c|}{\textbf{WUSTL-IIoT-2021 (Shortcut Learning Avoided, One-Shot Encoded)}} \\
\hline
[99.86\%, 99.89\%] & [99.89\%, 99.97\%] & [98.07\%, 98.51\%] & [99.99\%, 100.00\%] & [99.08\%, 99.16\%] & 228 \\
\hline
\multicolumn{6}{|c|}{\textbf{Backdoor}} \\
\hline
[99.96\%, 99.99\%] & [80.46\%, 99.29\%] & [57.89\%, 86.75\%] & [99.99\%, 100.00\%] & [83.86\%, 84.56\%] & 9 \\
\hline
\multicolumn{6}{|c|}{\textbf{Command Injection}} \\
\hline
[99.98\%, 100.00\%] & [90.36\%, 100.00\%] & [79.68\%, 97.35\%] & [99.99\%, 100.00\%] & [95.81\%, 96.19\%] & 3 \\
\hline
\multicolumn{6}{|c|}{\textbf{DoS}} \\
\hline
[99.72\%, 99.80\%] & [98.81\%, 99.17\%] & [99.87\%, 99.97\%] & [99.66\%, 99.76\%] & [99.40\%, 99.53\%] & 126 \\
\hline
\multicolumn{6}{|c|}{\textbf{Reconnaissance}} \\
\hline
[99.83\%, 99.90\%] & [94.33\%, 96.58\%] & [99.69\%, 100.00\%] & [99.82\%, 99.89\%] & [97.61\%, 97.89\%] & 57 \\
\hline
\end{tabular}%
}
\label{tab:MLP_CI_all_datasets}
\end{table*}

\subsection{Model Generalizability}
The NN[100] relu/adam d0.1 architecture achieved an accuracy above 97\% in all 18 scenarios, with a minimum of 98.03\% on the combined CICIDS2017 set, and an ROC-AUC above 99.5\% in 17 of the 18 scenarios. False alarming was consistently negligible: the FPR remained below 5\% in every scenario and at or below 0.5\% in 16 of them, peaking at 2.53\% on the Wednesday multiclass DoS subset. Training cost scaled with the size and heterogeneity of each subset rather than with its difficulty, with a median training time of 76.6~s; the aggregated scenarios were the most expensive (1588.62~s for the full CICIDS2017 set and 400.51~s for Wednesday DoS), whereas the single-attack MQTT scenarios were trained in as little as 6.43~s. Recall was therefore the discriminating metric: it reached or exceeded 95\% in 12 of the 18 scenarios---including all five MQTT scenarios, where F1-scores of 99.84--100.00\% were obtained but degraded on the sparsely represented attack classes, namely Infiltration (50.00\%), Bot (60.34\%), Backdoor (75.00\%) and the Patator family (76.59\%). This asymmetry, in which precision and FPR remain excellent while recall collapses on rare classes, is the expected behaviour of a cross-entropy-trained network under severe class imbalance, and it is reflected in the correspondingly lower MCC and Cohen's κ values for those scenarios (0.6123 and 0.6000 for Infiltration, against values above 0.99 for the MQTT scenarios).

\begin{figure}[htbp]
    \centering
    \subfloat[Classifier Errors on CICIDS\_2017\label{CE_CICIDS_2017}]{%
        \includegraphics[width=0.48\textwidth]{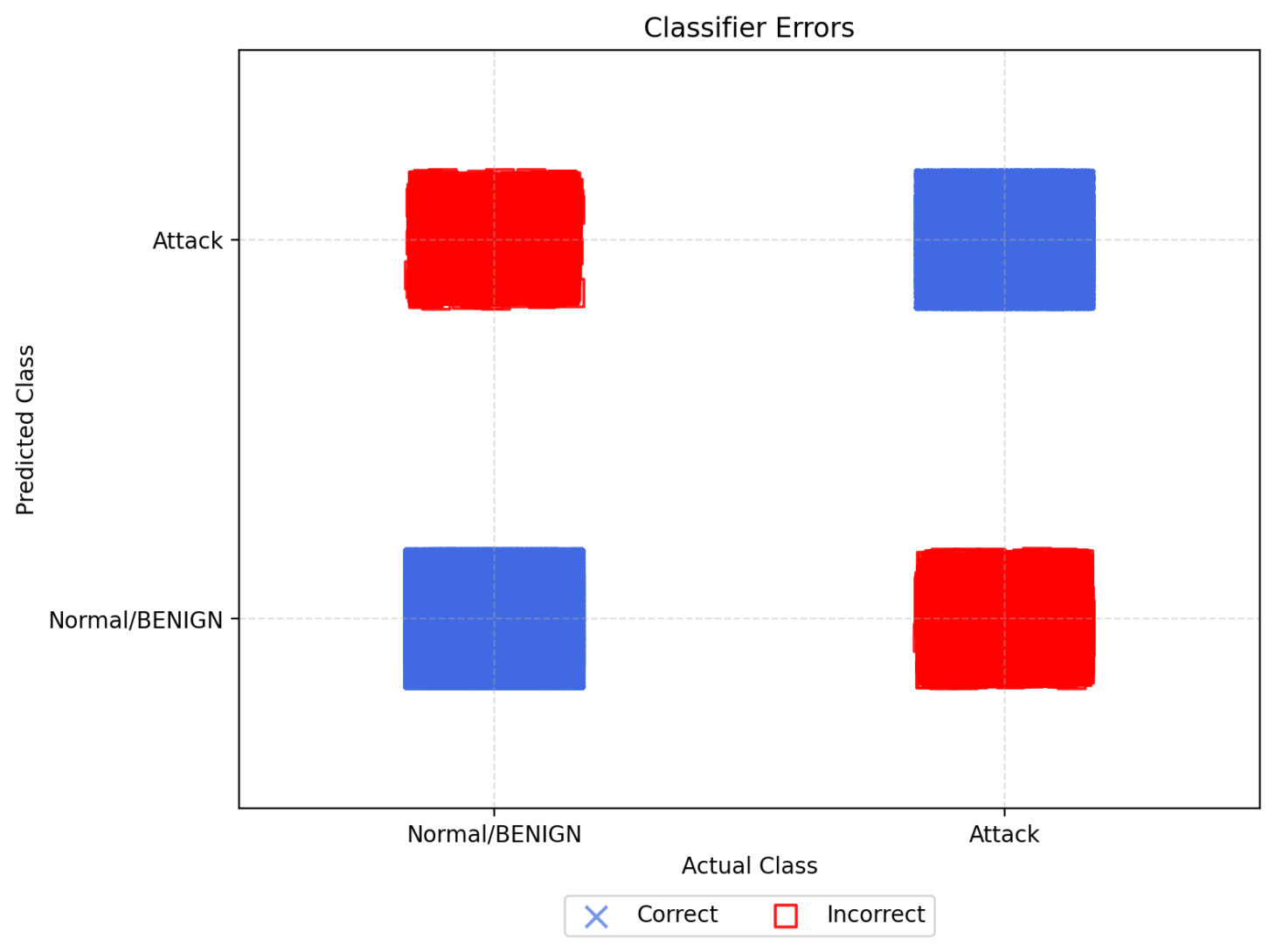}
    }
    \vspace{0.5em}
    \subfloat[Classifier Errors on MQTT\_IDS\_2020\label{CE_MQTT_2020_Full}]{%
        \includegraphics[width=0.48\textwidth]{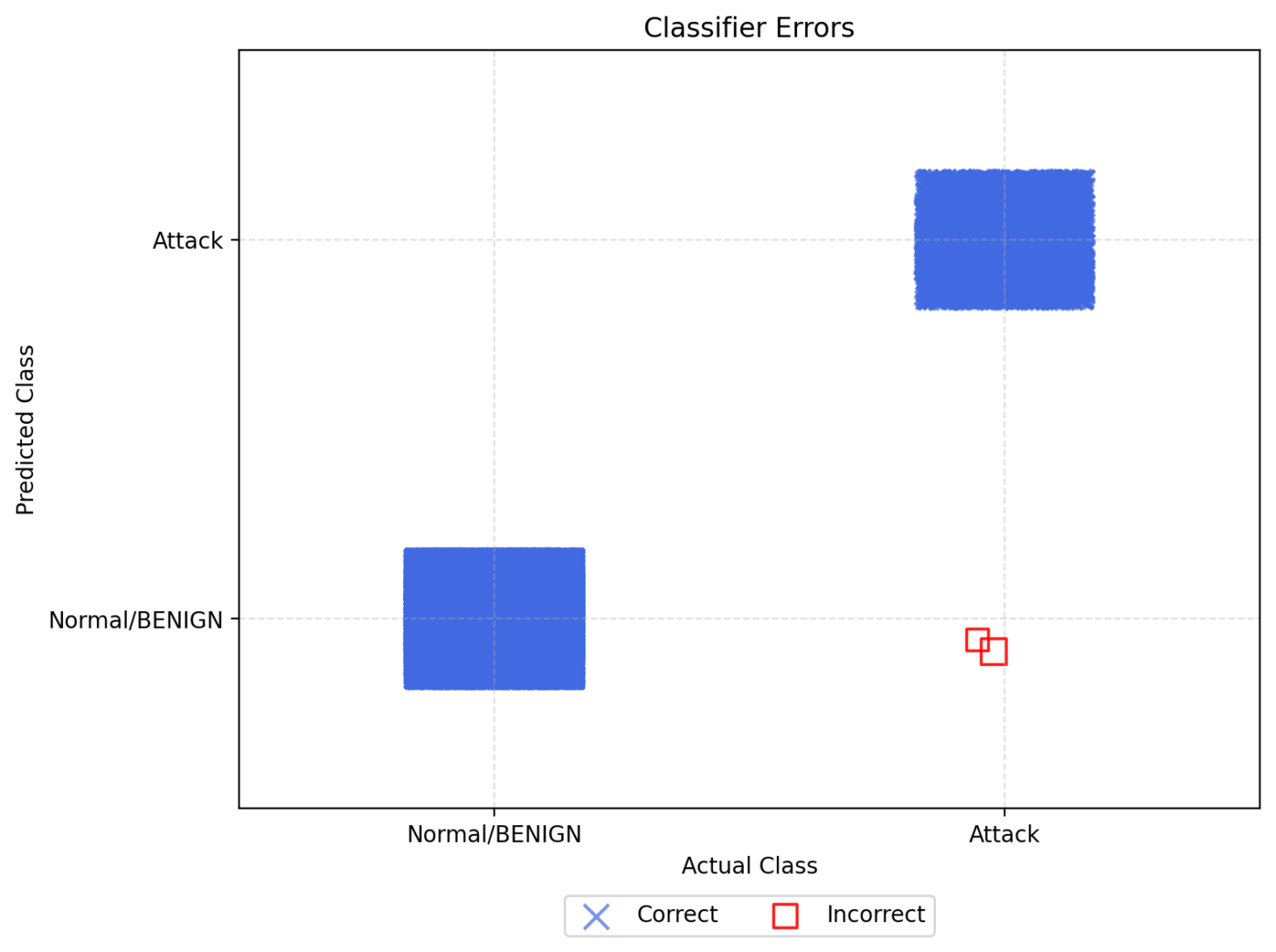}
    }
    \vspace{0.5em}
    \subfloat[Classifier Errors on TON\_IoT\label{CE_Wustl_Full}]{%
        \includegraphics[width=0.48\textwidth]{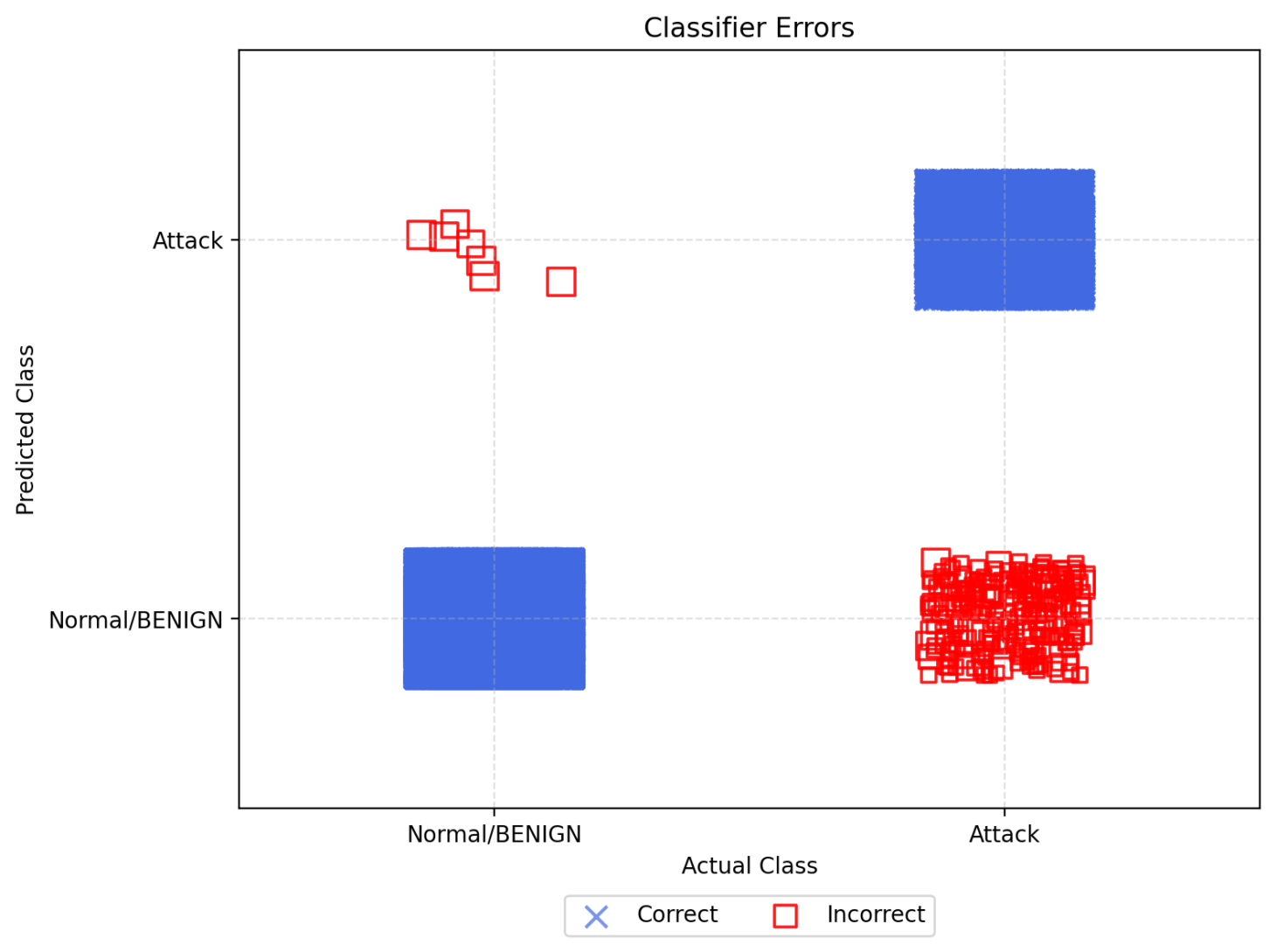}
    }
    \caption{NN-Adam classifier Errors for the full datasets versions}
    \label{fig:Classifier Errors for the full datasets}
\end{figure}

To further characterize the model's error structure, Fig. \ref{fig:Classifier Errors for the full datasets} presents classifier-error (CE) plots for one representative scenario from each dataset, where the axes denote the actual and the predicted class, correctly classified test instances are marked in black, and misclassified instances in red. For CICIDS2017 (Fig.\ref{CE_CICIDS_2017}), red markers populate both off-diagonal cells, indicating that benign flows predicted as attacks and attacks predicted as benign occur at comparable rates, consistent with the genuine overlap between the two traffic profiles in this dataset. For MQTT\_IDS\_2020 (Fig. \ref{CE_MQTT_2020_Full}), both diagonal cells are fully populated and only two attack instances are assigned to the normal class, with no false positives, which matches the near-saturated metrics and the short training times recorded on this dataset. For WUSTL-IIoT-2021 (Fig. \ref{CE_Wustl_Full}), the error pattern is markedly asymmetric: false positives are limited to a sparse group of benign instances, whereas missed attacks form a dense cluster in the Attack/Normal cell. The dominant failure mode is therefore under-detection rather than false alarming, which mirrors the recall deficits reported in Table \ref{tab:NN-Adam_performance_wustl_iiot_datasets} and suggests that a recall-oriented threshold calibration would be preferable in such deployment settings.

\makeatletter
\renewcommand{\thesubfigure}{\alph{subfigure}}
\renewcommand{\p@subfigure}
\makeatother

\subsection{Feature importance analysis of NN-Adam}
\begin{figure*}[!t]
    \centering
    \subfloat[NN-Adam feature importance on CICIDS\_2017\label{FI_CICIDS_2017}]{%
        \includegraphics[width=0.32\textwidth]{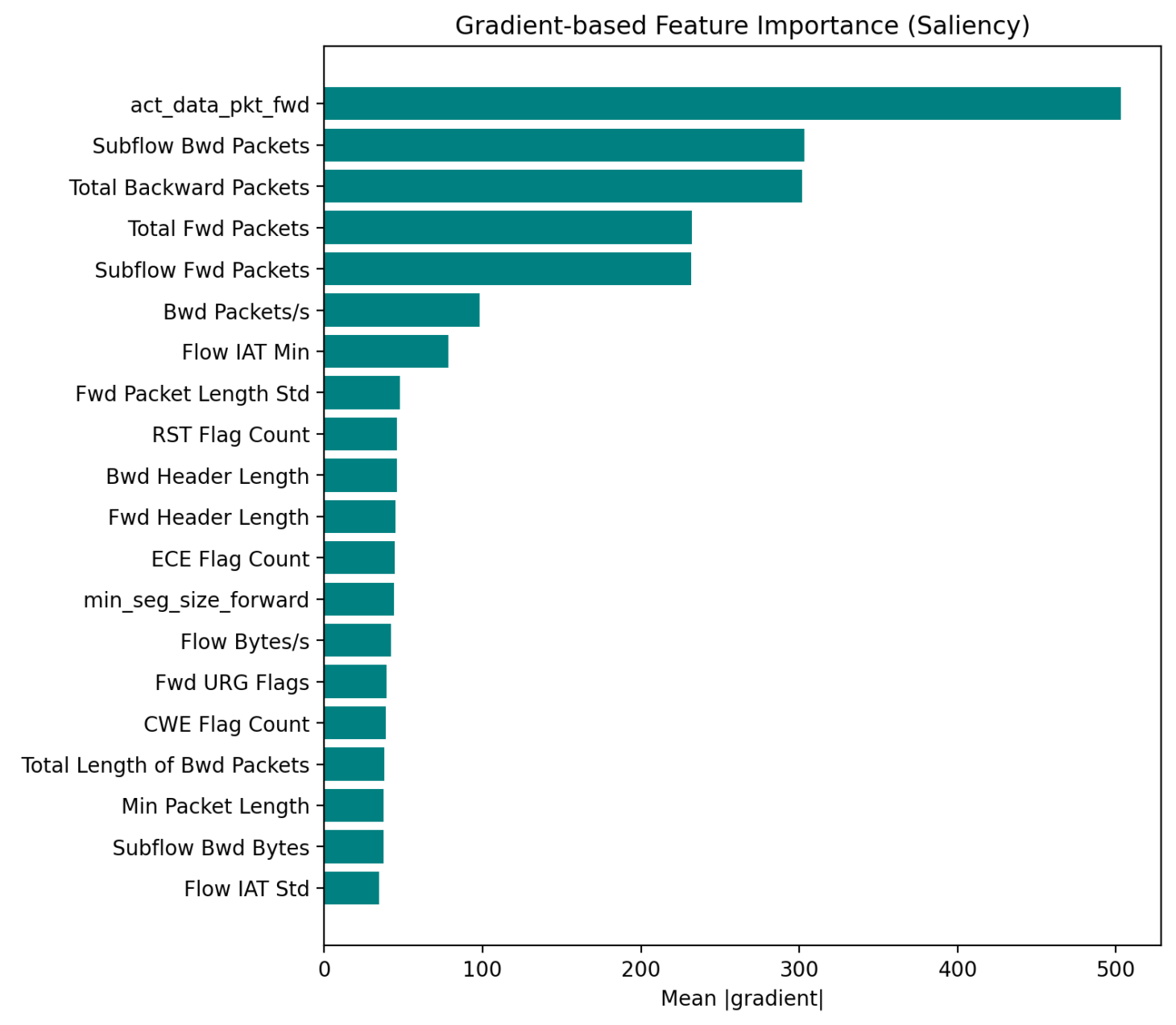}
    }\hfill
    \subfloat[NN-Adam feature importance on MQTT\_IDS\_2020\label{FI_MQTT_2020}]{%
        \includegraphics[width=0.32\textwidth]{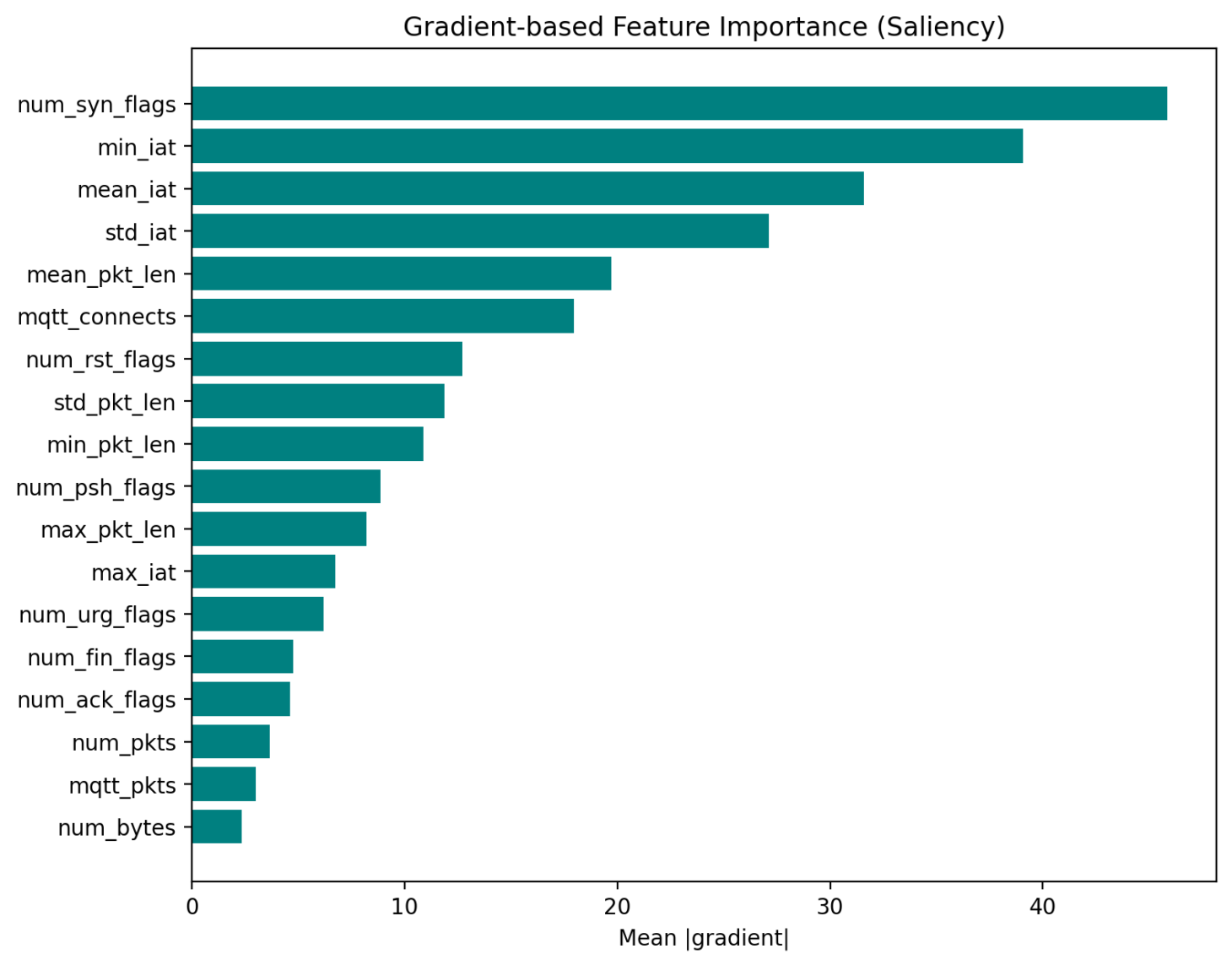}
    }\hfill
    \subfloat[NN-Adam feature importance on Wustl\_IIoT\_2021\label{FI_Wustl_2021}]{%
        \includegraphics[width=0.32\textwidth]{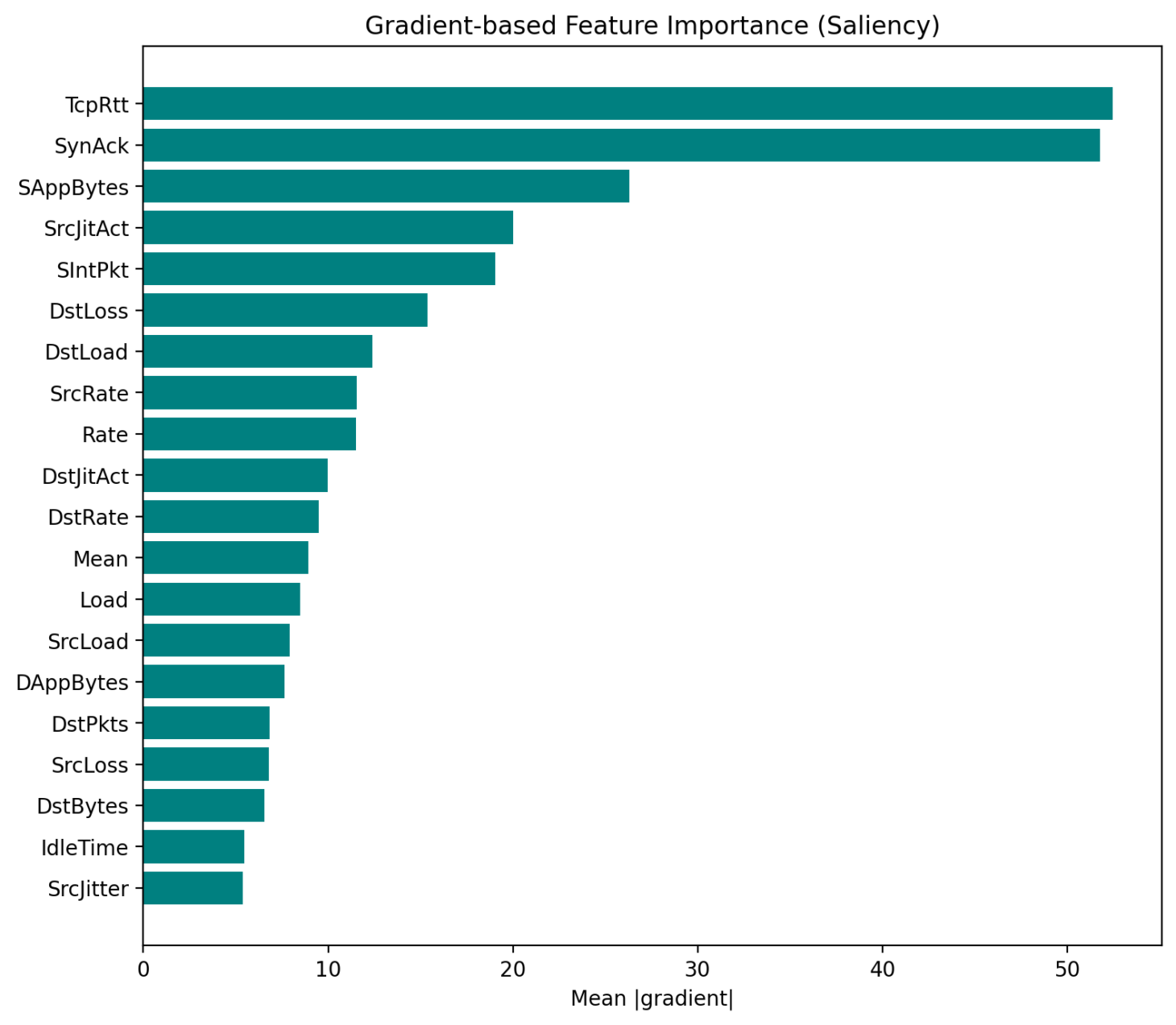}
    }
    \caption{NN-ADAM Feature Importance of CICIDS\_2017, MQTT\_IDS\_2020, and Wustl\_IIoT\_2021}
    \label{fig:Class-Saliency-All}
\end{figure*}

\color{black} Feature importance is evaluated based on the class-saliency of NN-Adam on the three scalability test scenarios (i.e., the merged datasets). Specifically, class saliency is computed by differentiating the log-probability of the attack class with respect to the input features, as formualted in equation \ref{eq:class-saliency} \color{black}. The class-saliency per feature per dataset can be seen in Figure \ref{fig:Class-Saliency-All}. We show the top 20 most important features in each dataset. 

\begin{equation}
c_i=\frac{1}{N}\sum_{k=1}^{N}
\left|
\frac{\partial \log P(y=\mathrm{Attack}\mid\mathbf{x}^{(k)})}
{\partial x_i^{(k)}}
\right|.
\label{eq:class-saliency}
\end{equation}

\subsubsection{Feature Importance of CICIDS\_2017}
In CICIDS\_2017 dataset, the importance was distributed upon more than 20 features. The top features, however, exposed a predominant focus on flow-volume and packet-count characteristics, with act\_data\_pkt\_fwd arising as the most crucial feature of importance at a mean saliency of roughly 500, about 1.7 times the next \color{black} feature as shown in Figure \ref{fig:Class-Saliency-All}(a). \color{black}Subflow Bwd Packets and Total Backward Packets followed in the 230–300 band, together with Total Fwd Packets and Subflow Fwd Packets. 5 of the top 10 most important features were packets transportation properties, summarizing the importance of them, although the subflow and total counters form near-duplicate pairs, so their saliency is split across redundant columns and should be read as a single volume factor. 2 of the top 10 were related to rate and Inter-arrival-Time, namely Bwd Packets/s and Flow IAT Min at approximately 80–100, also summarizing the importance of transmission patterns to detect relevant attacks such as DoS, DDoS and scanning activity. The remaining features formed a flat tail around 35–50, covering flag counts, header lengths and byte-level statistics, within which the ordering is not meaningfully separable. The top features showed the complexity of NID, emphasizing the necessity to analyze diversified dimensions of network traffic, including payload-bearing packet counts, directional volume asymmetry, and transmission patterns.

\subsubsection{Feature Importance of Wustl\_IIot\_2021}
In the WUSTL-IIoT dataset, TcpRtt had precedence with a mean saliency of roughly 52.5, followed closely by SynAck at 52 and source application bytes (SAppBytes) at 26. The analysis summarized the crucial role of connection-handshake timing attributes in industrial IoT network communications. Source jitter during active periods (SrcJitAct) and source inter-packet time (SIntPkt) further laid focus on the importance of comprehension of transmission regularity and typical inter-arrival behaviour. This dataset underscored the unique challenges of ID in industrial control environments, particularly in latency-sensitive IIoT deployments, where loss and load indicators such as DstLoss and DstLoad formed a secondary tier near 12–15 and the remaining rate, byte and jitter features tailed off below 10. The importance in this dataset was distributed across 20 features, \color{black} as shown in Figure \ref{fig:Class-Saliency-All}(b).\color{black}

\subsubsection{Feature Importance of Behavioral MQTT\_IDS\_2020} Unlike volume-centric approaches, the MQTT\_IDS\_2020 dataset focused on flag utilization and inter-arrival timing, with num\_syn\_flags emerging as the most critical feature at a mean saliency of roughly 46. Additionally, min\_iat (39) and mean\_iat (31.5) followed, closely trailed by std\_iat (27), laying focus on the importance of connection-establishment signaling and transmission patterns in ID. This dataset summarized the importance of monitoring at the timing level, displaying that ID expands beyond raw volume counters to a comprehensive examination of temporal flow behavior, with packet-length statistics and protocol-specific indicators such as mqtt\_connects forming a secondary tier near 18–20, and the plain volume features num\_pkts, mqtt\_pkts and num\_bytes ranking lowest below 4. The importance in this dataset was distributed among 18 features; as shown in \color{black} Figure \ref{fig:Class-Saliency-All}(c).\color{black}

\color{black}
\subsection{Cross-domain invariant Feature analysis}
The cross-invariant features among the three datasets as per NN-Adam saliency \color{black} are as follows:

\begin{enumerate}
    \item Behavioral MQTT\_IDS\_2020 and CICIDS\_2017 Invariant Features: min\_iat, std\_iat, min\_pkt\_len, num\_rst\_flags, num\_pkts
    \item Behavioral MQTT\_IDS\_2020 and Wustl\_IIoT\_2021 Invariant Features: mean\_iat, std\_iat, mean\_pkt\_len, max\_iat
    \item CICIDS\_2017 and Wustl\_IIoT\_2021 Invariant Features: std\_iat, DstRate, DstPkts, DstBytes, Load
    \item Behavioral MQTT\_IDS\_2020 and Wustl\_IIoT\_2021 and CICIDS\_2017 invariant features: std\_iat
\end{enumerate}

\subsection{Transfer Learning Results}
Tables~\ref{tab:dann_v3_perf} and~\ref{tab:dann_v3_tl} report the performance and transfer metrics of DANN\_V3 for the six ordered source-target pairs. All values come from a single run.

\subsubsection{Source Performance}
\color{black}The model consistently achieved near-optimal performance on the held-out source-domain test sets for all source-target pairs \color{black}, with an AUC of 99.71--100\%, an F1-score of 94.00--100\%, and an MCC of at least 0.9322. The training pipeline therefore functioned correctly, and the target results below are not explained by poor source learning.

\subsubsection{Target Performance}
Transfer performance varied substantially across dataset pairs. Meaningful transfer was observed for: 
\begin{enumerate}
    \item CICIDS\_2017$\rightarrow$WUSTL\_IIoT\_2021 (AUC 78.43\%, F1 72.59\%, MCC 0.7077).
    \item MQTT\_IoT\_2020$\rightarrow$CICIDS\_2017 (AUC 71.08\%, F1 44.62\%, MCC 0.3135). 
\end{enumerate}

The MQTT\_IoT\_2020$\rightarrow$WUSTL\_IIoT\_2021 pair achieved an AUC of 89.25\% but predicted no attacks (meaning F1-Score = 0\%) at the selected decision threshold. This suggests that the feature representations / score ranking transferred while the decision threshold learned on the source did not generalize to the target domain. 
The remaining pairs showed poor transferability. Specifically, CICIDS\_2017$\rightarrow$MQTT\_IoT\_2020 and WUSTL\_IIoT\_2021$\rightarrow$MQTT\_IoT\_2020 achieved AUC values of only 9.18\% and 4.78\%, respectively, indicating a complete inversion of the ranking learned on the source domain. Similarly, WUSTL\_IIoT\_2021 → CICIDS\_2017 produced an AUC of 42.93\% and a false positive rate of 70.96\%, reflecting weak discrimination and substantial miss-classification of benign traffic.

\subsubsection{Transfer Metrics and Feature Space Alignment}
CORAL and A-distance were reported for the input space and for the learned DANN feature space; the discriminator accuracy is the final training value.
The feature-space A-distance stayed close to its maximum of 2 in five of six pairs (1.9936 or higher in all but pairs 2 and 3, and 1.952 in pair 2), so a linear probe could still separate the domains in the learned features. Only MQTT\_IoT\_2020$\rightarrow$CICIDS\_2017 reduced the A-distance appreciably (1.9952 to 1.0656, a 46.59\% reduction), and it was the only pair in which the domain discriminator accuracy approached chance (53.86\%). The two pairs with an inverted ranking had discriminator accuracies of 98.39\% and 98.07\%. Transfer in the CICIDS\_2017$\rightarrow$WUSTL\_IIoT\_2021 and MQTT\_IoT\_2020$\rightarrow$WUSTL\_IIoT\_2021 pairs therefore occurred without measurable feature-space alignment. The CORAL values fell by 99.85--100\% for all pairs, but this compares the input space with the 100-dimensional post-BatchNorm feature space, so we do not interpret it as evidence of alignment. Because these results come from a single run without a source-only control, they should be read as indicative.

\begin{table*}[t]
\centering
\caption{Performance of DANN\_V3 on the source test set (S) and the full target set (T) for each source-target pair. Best epoch / epochs run is shown for each pair.}
\label{tab:dann_v3_perf}
\renewcommand{\arraystretch}{1.15}
\resizebox{\textwidth}{!}{
\begin{tabular}{|c|c|l|c|c|c|c|c|c|c|c|c|c|c|c|}
\hline
\textbf{\#} & \textbf{Domain} & \textbf{Dataset} & \textbf{Epoch} & \textbf{Acc (\%)} & \textbf{Prec (\%)} & \textbf{Recall (\%)} & \textbf{F1 (\%)} & \textbf{AUC (\%)} & \textbf{MCC} & \textbf{Kappa} & \textbf{Log Loss} & \textbf{MAE} & \textbf{RMSE} & \textbf{FPR (\%)} \\
\hline
1 & S & CICIDS\_2017 & 89/100 & 97.76 & 91.14 & 98.18 & 94.53 & 99.71 & 0.9322 & 0.9312 & 0.0655 & 0.0224 & 0.1496 & 2.34 \\
1 & T & MQTT\_IoT\_2020 & 89/100 & 93.05 & 0.00 & 0.00 & 0.00 & 9.18 & -0.0017 & -0.0001 & 1.0942 & 0.0695 & 0.2637 & 0.00 \\
\hline
2 & S & CICIDS\_2017 & 27/42 & 98.00 & 92.56 & 97.71 & 95.06 & 99.79 & 0.9387 & 0.9381 & 0.0550 & 0.0200 & 0.1414 & 1.93 \\
2 & T & WUSTL\_IIoT\_2021 & 27/42 & 96.25 & 77.73 & 68.09 & \textbf{72.59} & \textbf{78.43} & 0.7077 & 0.7059 & 0.3568 & 0.0375 & 0.1935 & 1.53 \\
\hline
3 & S & WUSTL\_IIoT\_2021 & 14/29 & 99.07 & 88.73 & 99.93 & 94.00 & 99.94 & 0.9369 & 0.9349 & 0.0259 & 0.0093 & 0.0964 & 1.00 \\
3 & T & CICIDS\_2017 & 14/29 & 31.75 & 12.89 & 42.80 & 19.81 & 42.93 & -0.2354 & -0.1501 & 3.9453 & 0.6825 & 0.8261 & 70.96 \\
\hline
4 & S & WUSTL\_IIoT\_2021 & 43/58 & 99.38 & 92.20 & 99.95 & 95.92 & 99.84 & 0.9568 & 0.9559 & 0.0251 & 0.0062 & 0.0787 & 0.66 \\
4 & T & MQTT\_IoT\_2020 & 43/58 & 48.99 & 0.00 & 0.00 & 0.00 & 4.78 & -0.2426 & -0.1364 & 3.0099 & 0.5101 & 0.7142 & 47.35 \\
\hline
5 & S & MQTT\_IoT\_2020 & 30/45 & 100.00 & 100.00 & 100.00 & 100.00 & 100.00 & 1.0000 & 1.0000 & 0.0001 & 0.0000 & 0.0000 & 0.00 \\
5 & T & CICIDS\_2017 & 30/45 & 78.58 & 45.47 & 43.79 & \textbf{44.62} & \textbf{71.08} & 0.3135 & 0.3135 & 2.2534 & 0.2142 & 0.4628 & 12.88 \\
\hline
6 & S & MQTT\_IoT\_2020 & 15/30 & 100.00 & 100.00 & 99.95 & 99.98 & 100.00 & 0.9998 & 0.9998 & 0.0003 & 0.0000 & 0.0057 & 0.00 \\
6 & T & WUSTL\_IIoT\_2021 & 15/30 & 92.72 & 0.00 & 0.00 & 0.00 & 89.25 & 0.0000 & 0.0000 & 1.1429 & 0.0728 & 0.2699 & 0.00 \\
\hline
\end{tabular}
}
\end{table*}

\begin{table*}[t]
\centering
\caption{Transfer-learning metrics of DANN\_V3 for each source-target pair}
\label{tab:dann_v3_tl}
\renewcommand{\arraystretch}{1.2}
\resizebox{\textwidth}{!}{
\begin{tabular}{|c|l|c|c|c|c|c|c|c|c|c|}
\hline
\textbf{\#} & \textbf{Source $\rightarrow$ Target} & \multicolumn{3}{c|}{\textbf{CORAL}} & \multicolumn{3}{c|}{\textbf{A-distance}} & \textbf{Disc.} & \textbf{Target} & \textbf{Target} \\
\cline{3-8}
 &  & \textbf{Input} & \textbf{Feat.} & \textbf{Red. (\%)} & \textbf{Input} & \textbf{Feat.} & \textbf{Red. (\%)} & \textbf{Acc (\%)} & \textbf{Acc (\%)} & \textbf{F1 (\%)} \\
\hline
1 & CICIDS\_2017 $\rightarrow$ MQTT\_IoT\_2020 & 0.0554 & $5.7\times10^{-5}$ & 99.90 & 1.9936 & 1.9480 & 2.29 & 98.39 & 93.05 & 0.00 \\
2 & CICIDS\_2017 $\rightarrow$ WUSTL\_IIoT\_2021 & 0.0910 & $9.9\times10^{-5}$ & 99.89 & 2.0000 & 1.9520 & 2.40 & 70.17 & 96.25 & 72.59 \\
3 & WUSTL\_IIoT\_2021 $\rightarrow$ CICIDS\_2017 & 1.6875 & $5.8\times10^{-4}$ & 99.97 & 1.9992 & 1.9880 & 0.56 & 76.93 & 31.75 & 19.81 \\
4 & WUSTL\_IIoT\_2021 $\rightarrow$ MQTT\_IoT\_2020 & 0.2833 & $4.3\times10^{-4}$ & 99.85 & 1.9992 & 1.9936 & 0.28 & 98.07 & 48.99 & 0.00 \\
5 & MQTT\_IoT\_2020 $\rightarrow$ CICIDS\_2017 & 1.3137 & $1\times10^{-6}$ & 100.00 & 1.9952 & \textbf{1.0656} & \textbf{46.59} & \textbf{53.86} & 78.58 & 44.62 \\
6 & MQTT\_IoT\_2020 $\rightarrow$ WUSTL\_IIoT\_2021 & 0.1311 & $3.1\times10^{-5}$ & 99.98 & 2.0000 & 2.0000 & 0.00 & 91.69 & 92.72 & 0.00 \\
\hline
\end{tabular}
}
\end{table*}

\section{Discussion}\label{Sec6-Discussion}
This section discusses the DANN parameter optimization process, challenges, limitations, and future work.
\subsection{Reasoning Behind the DANN Parameters Optimization}
Initially, DANN\_E1 failed because of implementation defects rather than non-transferability. The adversarial schedule $\alpha$ was tied to the 500-epoch cap, so early stopping ended training while $\alpha$ was still small and, together with $\lambda=0.1$, the domain classifier had almost no influence on the feature extractor. Separate source and target forward passes also contaminated the BatchNorm statistics of the label predictor with target data and fed the domain classifier single-domain batches. Heavy-tailed flow features scaled with source statistics, combined with an ineffective clipping bound, saturated the logits. Five of the six source models collapsed to predicting only the majority class. \\

In DANN\_E2, we targeted these defects with a single mixed source-target forward pass in which the label head sees only source rows, an $\alpha$ ramp over 10 epochs that is independent of the epoch cap, and a patience larger than the ramp. It also cycled the shorter loader so epochs were comparable across pairs, increased the batch size to 1024 to stabilize BatchNorm, clipped inputs at $\pm10\sigma$, and fitted the scaler on the source training split only. This restored source performance (AUC of at least 98.99\%), but target performance stayed at or below chance for most pairs and the feature-space A-distance was reduced by at most 0.36\%, so the adversary still did not align the domains. We attribute this to an adversary that was too weak ($\lambda$ was effectively unchanged), to unbounded checkpoint selection that could restore an early epoch, and to residual heavy tails that remained distinguishable between domains. \\

Thus, In DANN\_E3, we raised $\lambda$ to 0.5, widened the domain classifier to 128 units, lowered the learning rate and added weight decay and stronger dropout to stabilize the adversarial game, applied a signed log transform with $\pm5\sigma$ clipping, and started checkpoint selection only after the ramp. DANN\_V3 transferred meaningfully on two pairs (CICIDS\_2017$\rightarrow$WUSTL\_IIoT\_2021 and MQTT\_IoT\_2020$\rightarrow$CICIDS\_2017) but not on the rest. Only MQTT\_IoT\_2020$\rightarrow$CICIDS\_2017 showed feature-space alignment, and the first pair transferred without it, which suggests that the shared features themselves, rather than the adversarial alignment, carried the signal. The failures, including inverted target rankings, are consistent with a shift in the class-conditional behavior of the features, with differing attack prevalence, and with the small shared feature sets (8 to 16 features), which marginal alignment alone cannot correct. We did not run ablations, so these explanations remain hypotheses. Manual tuning is unlikely to resolve this. The hyperparameters interact (adversarial weight, ramp, learning rate, regularization, discriminator size, preprocessing), target AUC changed by more than 30 points between DANN\_V2 and DANN\_V3 on several pairs, and each run takes between 550 and 2{,}200 seconds per pair. 

\subsection{Challenges in Cross-Domain Network Transfer Learning}
Following are the major challenges we faced, in which could affect succeeding in Cross-Domain Network Transfer Learning, in which researchers in this area must beware or resolve:

\subsubsection{Datasets Containing Non-Behavioral Features} 
Many public IDS datasets, including MQTT-IDS-2020, would get published with precomputed features that describe where or when traffic was observed rather than how a device or protocol behaves, such as IP addresses, port numbers, and absolute timestamps. In controlled testbeds, these fields correlate almost perfectly with the labels, so classifiers can reach near-perfect accuracy by learning shortcuts instead of attack behaviour, which inflates reported performance and prevents it from transferring to other networks. Our work addresses this by re-extracting behavioural features directly from the original PCAP files instead of using the provided CSVs in the MQTT-IDS-2020 dataset.

\subsubsection{Aligning Datasets Across Different Feature Levels}
It is not enough to select the datasets based on them being network datasets only. Network datasets can be meant for different levels of the network (e.g Network, Host, Communication). Thus, when selecting datasets with the intention of cross-domain transfer learning, all datasets must be ensured to be at the same features level. In our case, we ensured all our network data contain features at its network level. 

\subsection{Limitations}
The limitations of our work can be summarized with the following:
\begin{itemize}
    \item Experimentation of one Transfer Learning Technique: \\ This study targeted transfer learning with DANN only, as transferring requires multiple depth experimentation rather just testing and comparing several TL models without real results or with an excessive number of experiments. 
    \item The Failure of DANN\_E3 on the other pairs:\\ Despite good performance on generlizability and scalability tests, and the meaningfully transferring on 2 of the source-target pairs, DANN\_E3 did not transfer on the remaining four source-target pairs under our manually optimized hyperparameters after 3 experiments. 
\end{itemize}

\subsection{Future Work}
Our Future work will include the following:
\begin{itemize}
    \item Transfer Learning Hyperparameter Metaheuristic optimization, mainly starting from DANN\_E3 in which we proposed in this study.
    \item Other transfer learning techniques can be targeted in depth for experimentation using the same SGT-CD-IDS-FI\_V2 framework or with minor changes/enhancements.
    \item The testing of other DL models and other transfer learning models, following the same proposed framework process or an enhanced version of it. 
    \item This study and its framework deliberately avoid synthetic data balancing techniques, such as SMOTE or GAN-based oversampling, and recommend that others do the same, in order to preserve the realism of the data. That said, synthetic balancing may turn out to be less harmful than assumed under certain conditions, for example when applied only to the training split or when the synthetic samples are validated against real traffic. We leave a systematic investigation of these possibilities to future work.
\end{itemize}

\section{Conclusion}\label{Sec7-Conclusion}
This paper presented the SGT-CD-IDS-FI\_V2 framework for building scalable, generalizable, and transferrable  cross-domain network intrusion detection systems. It includes a generlizability, scalability, and trasnferability test in with specific requirements such as preprocessing steps identified to achieve them. In this study, we use NN-ADAM, a lightweight based intrusion detection model, and examined how well it holds up when moved across network domains. The goal was two fold: to build a detector that is accurate, and to find out whether a model trained on one network could be reused on another without retraining. To put this to the test, we evaluated the model on three carefully selected datasets: CICIDS\_2017, WUSTL\_IIoT\_2021, and MQTT\_IDS\_2020, which included 15 individual scenarios for a generaliezability test and 3 combined scenarios for scalability test, involving 13 attacks types. We went through multiple preprocessing steps, including feature name unification, shortcut learning avoidance, ensuring data realism, binarization, and scaling. The NN-Adam scored high results (>90\%) across all metrics and low error metrics results (<0.13), and similarly on the calculated wilson confidence intervals. Our time and space complexity analysis also showed that the model itself is small, with at most about 7.7 thousand parameters, so its memory cost is dominated by the dataset rather than by the network. To test cross-domain reuse, we investigated transfer learning(TL) with a domain adversarial neural network (DANN) on six source-target pairs of the three combined datasets forementioned. The datasets had in 8 to 16 features in common between them. We ran DANN at three different experiments with enhanced configuration at each run (totalling 18 executions). The first experiment produced failing results because of implementation problems rather than the data: the adversarial term was effectively switched off, and the BatchNorm statistics were polluted by target data. In the second experiment, we fixed these problems and restored source performance, but it still did not align the domains. In the third experiment, with a stronger adversary and a more robust preprocessing, DANN transferred meaningfully on two pairs, CICIDS\_2017 --> WUSTL\_IIoT\_2021 and MQTT\_IDS\_2020 --> CICIDS\_2017, and Feature-space alignment was reached on one of these pairs.

\section*{List of Abbreviations}
\renewcommand{\arraystretch}{1.3}
\resizebox{\columnwidth}{!}{%
\begin{tabular}{ll}
    5G   & Fifth Generation\\
    6G   & Sixth Generation\\
    ACC  & Accuracy rate\\
    AUC  & Area Under the Curve \\
    BFGS & Broyden-Fletcher-Goldfarb-Shannon\\
    CAs  & Certificate Authorities\\
    CE   & classifier error\\
    CI   & confidence intervals\\
    CNN  & Convolutional neural network\\ 
    DANN & Domain-Adversarial NN\\
    DL   & Deep Learning\\
    DR   & Detection Rate\\
    DNN  & Deep Neural Network\\
    DoS  & Denial-of-Service\\
    DDoS & Distributed denial-of-service\\
    ECE  & Expected Calibration Error\\
    EWMA & Exponentially Weighted Moving Average\\
    FI   & Feature Importance\\
    FL   & Federated Learning \\
    FPR  & False Positive Rate \\
    FS   & Feature Selection\\
    FTP  & File Transfer Protocol\\
    GRU  & Gated Recurrent Unit Networks\\
    ICS  & Industrial Control System\\
    IDS  & Intrusion Detection System\\
    IoT  & Internet of Things\\
    IIoT & Industrial IoT\\
    IoMT & Internet of Medical Things\\
    KPIs & Key Performance Indicators\\
    LBFGS & Limited Memory BFGS \\
    LSTM & Long-Short Term Memory\\
    MAE  & Mean Absolute Error\\
    MCC  & Matthews correlation coefficient \\
    MITM & Man-in-the-Middle\\
    ML   & Machine Learning\\
    MLP  & Multi-Layer Perceptron\\ 
    MQTT & Message Queue Telemetry Transport Protocol\\
    NDAE & Non-Symmetrical Deep Auto-encoder\\
    NIDS & Network Intrusion Detection System\\ 
    PKI  & Public Key Infrastructure\\
    RMSE & Root Mean Square Error\\ 
    RNN  & Recurrent Neural Network\\
    ROC  & Receiver Operating Characteristic\\
    SCADA & Supervisory Control and Data Acquisition\\
    SDN  & Software-Defined Networking\\
    SGD  & Stochastic Gradient Descent\\
    SMOTE & Synthetic Minority Oversampling Technique\\
    SSH  & Secure Shell\\
    SVM  & Support Vector Machine\\
    TCP  &  Transmission Control Protocol\\
    TPR  & True Positive Rate\\
    UDP  & User Datagram Protocol\\ 
    TL & Transfer Learning \\
    TT   & Training Time\\
    XAI  & Explainable Artificial Intelligence\\
    XSS  & Cross-Site Scripting\\\\
    1SE  & One Shot Encoded\\
    GRL  & Gradient Reversal Layer\\
    SGT  & Scalable, Generalizable, Transferrable\\
    CD   & Cross Domain\\
    U2R  & User-to-Root\\
    R2L  & Remote-to-Local\\
    HTTP &  Hypertext Transfer Protocol\\
    GAN  & Generative Adversarial Networks \\
    SHAP & Shapley Additive Explanations\\
    CSV  & Comma Separated Values\\
    PCAP & Packet Capture\\
    SQL  & Structured Query Language\\
    AE   & Autoencoder\\    
\end{tabular}
}

\bibliographystyle{IEEEtran}
\bibliography{resources}

\end{document}